\documentclass[twocolumn]{aastex631}
\usepackage{amsmath}
\usepackage{wrapfig}
\usepackage{svg}
\usepackage{comment}
\usepackage{booktabs}
\usepackage{tabularx}
\usepackage{array}
\usepackage{xcolor}

\newcommand{\Mb}{M_{\bullet}}
\newcommand{\Mbh}{M_{\bullet,h}}
\newcommand{\Mbs}{M_{\bullet,s}}
\newcommand{\Mbw}{M_{\bullet,\rm w}}

\newcommand{\kms}{~{\rm km/s}}

\renewcommand{\l}{\left}
\renewcommand{\r}{\right}
\newcommand{\lrp}[3]{\left(\frac{#1}{#2}\right)^{#3}}

\newcommand{\RJ}[1]{\mathcal{R}\left(#1\right)}

\newcommand{\ttb}{T_{\rm rlx}}

\newcommand{\tdf}{T_{\rm DF}}
\newcommand{\tev}{T_{\rm ev}}

\newcommand{\pc}{~{\rm pc}}

\newcommand{\kpc}{~{\rm kpc}}
\newcommand{\Gyr}{~{\rm Gyr}}
\newcommand{\Myr}{~{\rm Myr}}
\newcommand{\pyr}{~{\rm yr}^{-1}}
\newcommand{\AU}{~{\rm AU}}

\newcommand{\Msun}{{M_{\odot}}}
\newcommand{\Rsun}{{R_{\odot}}}

\newcommand{\vrel}{v_{\rm rel}}

\newcommand{\Rh}{R_{\rm in}}
\newcommand{\rh}{r_{\rm in}}
\newcommand{\rhw}{r_{\rm in,w}}
\newcommand{\rts}{r_{\rm ts}}
\newcommand{\rlc}{r_{\rm lc}}
\newcommand{\rlcb}{r_{\rm lc, b}}

\newcommand{\Rlch}{R_{\rm lc, h}}
\newcommand{\rtc}{r_{c,\rm tide}}
\newcommand{\rtcb}{r_{c,\rm tide}^{\l(\rm bin \r)}}

\newcommand{\Rvir}{R_{\rm vir}}
\newcommand{\Rbou}{R_{\rm bound}}

\newcommand{\fb}{f_{\rm b}}
\newcommand{\Rsmbhb}{R_{\rm SMBHB}}

\newcommand{\Rtc}{R_{c,\rm tide}}
\newcommand{\Qmax}{\bar{\mathcal{Q}}_{\max}}

\newcommand{\rQ}{r_{\mathcal{Q}}}

\newcommand{\abmax}{a_{\rm b,\max}}

\newcommand{\sigin}{\sigma_{\rm in}}

\newcommand{\GamIso}{\Gamma_{\rm TDE}^{\l(\rm 2B\r)}}
\newcommand{\GamHIso}{\Gamma_{\rm Hills}^{\l(\rm 2B\r)}}
\newcommand{\GamTid}{\Gamma_{\rm TDE}^{\l(\rm tide\r)}}
\newcommand{\GamTDE}{\Gamma_{\rm TDE}}

\newcommand{\GamWanb}{\Gamma^{\l(\rm wand\r)}_{\rm bound}}
\newcommand{\GamWanc}{\Gamma^{\l(\rm wand\r)}_{\rm capture}}
\newcommand{\GamHTid}{\Gamma_{\rm Hills}^{\l(\rm tide\r)}}
\newcommand{\GamHTidP}{\bar{\Gamma}_{\rm Hills}^{\l(\rm tide\r)}}
\newcommand{\GamTidh}{\Gamma_{\rm lc, h}^{\l(\rm tide\r)}}
\newcommand{\GamHTidh}{\Gamma_{\rm Hills,h}^{\l(\rm tide\r)}}
\newcommand{\GamIMBH}{\Gamma_{\rm TDE, IMBH}}

\newcommand{\Foff}{\mathcal{F}_{\rm offset}}

\newcommand{\tFoffobs}{\widetilde{\mathcal{F}}_{\rm offset,obs}}
\newcommand{\Noff}{\mathcal{N}_{\rm offset}}
\newcommand{\tNoff}{\widetilde{\mathcal{N}}_{\rm offset}}

\newcommand{\fsat}{f_{\rm sat}}
\newcommand{\Psat}{P_{\rm sat}}
\newcommand{\epsat}{\mathcal{E}_{\rm TDE}}

\newcommand{\Vobs}{V_{\rm obs}}

\newcommand{\nsat}{n_{\rm sat}}

\newcommand{\mb}{m_{\rm b}}
\newcommand{\ab}{a_{\rm b}}

\newcommand{\Ns}{N_{\star}}
\newcommand{\ms}{m_{\star}}
\newcommand{\Rs}{R_{\star}}

\newlength{\tdeavail}

\definecolor{commentgreen}{RGB}{30,155,140}

\graphicspath{{graphs/}}

\begin{document}

\title{The Origin and Implications of Off-Nuclear Tidal Disruption Events}

\correspondingauthor{Barak Rom}
\email{barak.rom@princeton.edu}
\author[0000-0002-7420-3578]{Barak Rom}
\affiliation{Department of Astrophysical Sciences, Princeton University, Princeton, NJ 08544, USA}

\author[0000-0001-9185-5044]{Eliot Quataert}
\affiliation{Department of Astrophysical Sciences, Princeton University, Princeton, NJ 08544, USA}


\begin{abstract}
\noindent 
Recent observations of tidal disruption events (TDEs) kiloparsecs away from their host galaxies' centers reveal the presence of off-nuclear supermassive black holes (SMBHs). 
Such SMBHs may reside in infalling satellites or have been previously ejected from the galaxy center. 
We argue that putting off-nuclear TDEs in context requires understanding the full population of TDEs in satellite galaxies, defined in terms of sources that are or are not within the virial radius of a more massive host. 
Based on models calibrated to galaxy populations, we find that the rate of TDEs in satellite galaxies is $\sim 25 \%$ of that in central galaxies, with
off-nuclear TDEs at offsets $\lesssim10\kpc$ accounting for a few percent of all TDEs.
SMBHs in infalling satellites should have off-nuclear TDE rates that scale roughly linearly with distance from the host center.
SMBHs previously ejected from the nucleus may be more concentrated in the inner galaxy. 
We identify five TDEs in current samples -- AT2019qiz, AT2020vwl, AT2023clx, AT2025eve, and AT2022wtn -- that are in galaxy groups or merging galaxy pairs. 
At smaller SMBH separations, TDE rates increase by orders of magnitude; 
however, the shorter inspiral times and stellar depletion result in only a fraction of a percent of TDEs occurring at separations below $\sim 1\pc$.
These events may be identified in galaxies that appear too massive given the TDE properties. 
Off-nuclear TDEs can also probe intermediate-mass black holes, although fainter flares and uncertain rates limit their detectability in flux-limited surveys.  The Hills binary disruption rate is enhanced at larger SMBH separations than the TDE rate, potentially producing more hypervelocity stars and repeating TDEs. 
\end{abstract}


\section{Introduction}\label{sec:intro}
The tidal disruption of a star by a supermassive black hole (SMBH) provides a unique probe into the centers of otherwise quiescent galaxies.
First theorized several decades ago \citep{Hills_1975,Rees_88}, tidal disruption events (TDEs) are now regularly observed, with over $200$ events detected so far \citep{Hammerstein_2023,Yao_2023,Langis_2026,Franz_2026}, thanks to wide-field surveys, such as ASAS-SN \citep{Jayasinghe_2018} and ZTF \citep{Bellm_2019} in the optical, and eROSITA \citep{Grotova_2025,Zhang_2026} and Einstein Probe \citep{Yuan_2025} in X-rays.

The number of observed TDEs is expected to increase by an order of magnitude over the coming years \citep{van_Velzen_2011,Bricman_2020,Karmen_2026}, with Vera C. Rubin Observatory's Legacy Survey of Space and Time \citep[LSST;][]{Ivezic_2019} and the Roman Space Telescope \citep{Rose_2021} now underway, and future UV observatories such as ULTRASAT \citep{Shvartzvald_2024} and UVEX \citep{Kulkarni_2021}. 

In standard estimates, the TDE rate is set by two-body scattering among stars, which can drive them onto highly eccentric orbits leading to their tidal disruption. 
This yields a typical TDE rate of $\sim 10^{-4}\pyr$ \citep{Magorrian_1999,Wang_2004,Stone_2016}.

A hard SMBH binary (SMBHB) can trigger a short-lived burst of TDEs (typically less than~$\sim1\Myr$ long), with rates enhanced by orders of magnitude relative to the standard rate before declining as the surrounding stellar cusp is depleted \citep{Chen_Mag_2008,Lezhnin_2019}.
The enhancement arises from secular Kozai-Lidov oscillations \citep[KL; see review by][]{Naoz_2016} and chaotic three-body encounters, and has been extensively studied for disruptions by both the primary \citep[e.g.,][]{Ivanov_2005,Chen_2009,Chen_2011,Wegg_2011,Darbha_2018,Li_2017,Li_2019} and secondary \citep[e.g.,][]{Li_2015,Mockler_2023,Melchor_2024,Melchor_2025} SMBHs.

While TDEs are strongly associated with, and searched for at, centers of galaxies, recent observations have revealed a growing population of off-nuclear TDEs, detected in the optical: 
AT2024tvd \citep{Yao_2025_offset,Sfaradi_2025,Patra_2025,Guolo_2026a}, 
AT2025abcr \citep{Stein_2026,Patra_2026},  AT2023mfm \citep{Sfaradi_2026,Li_2026}, and AT2024dky \citep{Yao_2026};
and in X-rays:
3XMM J215022.4-055108 \citep{Lin_2018,Lin_2020} and EP240222a \citep{Jin_2025}. 
In all cases, the otherwise ordinary TDEs appear at distances of $\approx1-35\kpc$ from massive galaxies, with stellar masses $M_{\star}\sim10^{11}\Msun$, corresponding to central SMBHs of $\Mb\sim10^8\Msun$. 
The inferred masses of the disrupting BHs place them in the low end of the SMBH mass range ($\Mb\lesssim10^{6-7}\Msun$) and potentially in the intermediate-mass black hole (IMBH) regime, $10^3\Msun\lesssim\Mb\lesssim10^5\Msun$, particularly for the X-ray selected sources.

Additional X-ray TDE candidates offset from their host centers were previously reported, including ESO243-49 HLX-1 \citep{Farrell_2009,Farrell_2012,Yu_2026}, 
and 3XMM J141711.1+522541 \citep{Lin_2016}. 
Both candidates have been suggested to be tidal disruptions by IMBHs.

The presence of an SMBH several kiloparsecs from its host galaxy's center can be explained by either an ongoing minor merger, in which a satellite galaxy sinks inwards, or an ejection from the center by a post-merger gravitational wave (GW) recoil or a three-body interaction with a pre-existing SMBHB \citep{Yao_2025_offset,Stein_2026}.  

In the minor merger scenario, a population of off-nuclear TDEs with separation of order $\sim1-10\kpc$ should be associated with a much larger population of TDEs at larger separations; this is directly analogous to how there are more satellite galaxies in the outskirts of halos relative to the inner parts of galaxies \citep[e.g.,][and see \S\ref{sec:obs_P}]{SAGAIII_2024}.  Indeed, we suggest that quantifying the TDE population in terms of satellites and centrals defined in terms of halos, as is done for galaxies, is necessary for interpreting the off-nuclear TDEs.  Part of the goal of this paper is to provide simple theoretical models of the expected connection between off-nuclear TDEs and the broader population of TDEs in satellite galaxies.

One expected distinction between galaxy-scale off-nuclear TDEs and the broader population of TDEs in satellite galaxies is that the kpc-scale separation TDEs should be associated with lower stellar masses because of strong tidal stripping (and possibly environmental quenching), while at larger separations the galaxy hosting the TDE will be comparatively unperturbed.  TDEs are potentially unique in providing a way to detect heavily stripped small-separation `galaxies' that would be missed in galaxy surveys.   

In this paper, we discuss the origin of the observed offset TDEs and their broader astrophysical implications.
Focusing on minor mergers, in \S\ref{sec:framework}, we outline our galaxy model and briefly review the satellite's orbital evolution (\S\ref{sec:intro_merger}) and the loss cone theory underlying TDE rate calculations (\S\ref{sec:lc_intro}).
In \S\ref{sec:tides}, we estimate the TDE rates for the satellite and host SMBHs, as well as the stellar binary disruption rate, throughout the merger.
In \S\ref{sec:obs}, we explore our model's observational implications and predictions, including the prospects for using offset TDEs to probe IMBHs. In \S\ref{sec:wand_smbh}, we calculate the disruption rates for SMBHs that were ejected from galactic centers.
We conclude in \S\ref{sec:sum}. 

Readers interested primarily in our discussion of the observational implications can move directly to \S\ref{sec:obs}.

\section{Theoretical framework}\label{sec:framework}
We model both the host galaxy and its satellite as containing an SMBH, with masses $\Mbh$ and $\Mbs$, respectively, surrounded by a stellar cluster. 
As a fiducial model, motivated by observed offset TDEs, we adopt $\Mbh=10^8\Msun$ and $\Mbs=10^6\Msun$. 
We discuss in \S\ref{sec:imbh} implications for lower-mass satellites that may host IMBHs.

For the stellar clusters, we adopt a single-mass population, $\ms=\Msun$, with a broken power-law density profile, 
\begin{equation}\label{eq:rho}
    \rho\l(r\r)=\frac{\Mb}{2\pi\rh^3}\lrp{r}{\rh}{-\gamma},
\end{equation}
corresponding to a singular isothermal sphere outside the SMBH's radius of influence \citep[$\gamma=2$ for $r>\rh$;][]{Binney_Tremaine} and a \cite{BW_76} cusp within it ($\gamma=7/4$ for $r\lesssim\rh$; hereafter, BW cusp).
Here, $\Mb$ is the SMBH mass, and $\rh$ is its radius of influence, enclosing a comparable stellar mass and given by  
\begin{equation}\label{eq:Rh}
    \rh\approx\frac{G\Mb}{\sigin^2}\approx 1\pc \lrp{\Mb}{10^6\Msun}{1/2},
\end{equation}
where $\sigin$ is the characteristic velocity dispersion.
Throughout the paper, we adopt the empirical relation $\Mb\propto\sigin^4$ \citep{Tremaine_2002,Kormendy_2013}, as used in the second expression of Eq.~(\ref{eq:Rh}).

We use Eq.~(\ref{eq:rho}) as an effective total mass profile to estimate dynamical friction and velocity dispersion, consistent with approximately flat rotation curves \citep{Koopmans_2009,Cappellari_2015}. 
Realistically, the stellar density declines more steeply in the outskirts, so our model overestimates the outer stellar mass retained by tidally stripped satellites. 
However, since these stars contribute negligibly to the TDE rate, which is the focus of this paper, we adopt this simplified approach without separately modeling the stellar and dark matter components.

\subsection{Minor mergers overview}\label{sec:intro_merger}
Minor galaxy mergers typically evolve through several dynamical stages \citep{Begelman_1980,Yu_2002,Merritt_2005}. Initially, the satellite sinks through the host's halo due to dynamical friction (DF), while tidal forces simultaneously strip its outskirts (\S\ref{sec:intro_df}).
As the satellite approaches the host's radius of influence, the two SMBHs form a binary, with its orbital evolution gradually shifting from being set by DF to being dominated by slingshot encounters with surrounding stars (\S\ref{sec:smbhb}).
Finally, if the binary reaches sufficiently small separations, GW emission takes over, driving the SMBHs toward coalescence.

In the following, we denote distances from the center of the host galaxy with capital $R$ and distances from the center of the satellite with lowercase $r$. 
Other relevant quantities are distinguished by the subscripts $h$ and $s$, for host and satellite, respectively.

\subsubsection{Dynamical friction driven inspiral} \label{sec:intro_df}
For a satellite of total mass $M_s$ on a circular orbit, the DF timescale is given by \citep{Binney_Tremaine}
\begin{equation} \label{eq:Tdf}
    \tdf\approx \frac{0.5 \sigma\l(R\r)^3}{\rho_h\l(R\r)G^2 M_s\l(R\r)\log\Lambda_s},
\end{equation}
where $\sigma\l(R\r)$ is the local velocity dispersion and $\log\Lambda_s\approx \log\l(\Mbh/\Mbs\r)\approx5$.

The mass of the satellite is stripped by the tides of the host. 
We therefore truncate its density profile at the tidal stripping radius, $\rts$, where its self-gravity is comparable to the host's tidal force
\begin{equation}\label{eq:r_ts}
\begin{aligned}
    \frac{\rts}{R}&\approx \l\{\frac{M_s\l(\leq \rts\r)}{M_h\l(\leq R\r)}\r\}^{1/3}\approx \left\{\def\arraystretch{1}\begin{tabular}{@{}l@{\quad}l@{}}
        $\l(\Mbs/\Mbh\r)^{1/3}$ & $R\ll \Rh$, \\
        $\sigma_s/\sigma_h$ & $R\gg\Rh$. \\
        \end{tabular}\right.
\end{aligned}
\end{equation}

For $R\gg\Rh$, the DF timescale increases linearly with the host-satellite separation, yielding
\begin{equation}\label{eq:Tdf_2}
    \tdf\l(R\gg\Rh\r)\approx \frac{0.3}{\log\Lambda_s}\lrp{\sigma_h}{\sigma_s}{3} P\l(R\r),
\end{equation}
where $P\l(R\r)$ is the orbital period.

Well within the host's radius of influence, the scaling of the DF timescale changes: the velocity dispersion becomes Keplerian, the density grows as $R^{-\gamma}$, and the satellite mass is roughly constant, $M_s\approx\Mbs$. 
Together, these scalings yield $\tdf\l(R\ll \Rh\r)\propto R^{\gamma-3/2}$. 
Hence, within a BW cusp, the DF timescale flattens, weakly decreasing as $R$ shrinks ($\tdf\propto R^{1/4}$).

\subsubsection{Bound SMBH binary \& merger}\label{sec:smbhb}
Once the two SMBHs form a bound binary the efficiency of DF decreases \citep{Matsubayashi_2007,Dosopoulou_2017}, while gravitational slingshot encounters with stars become increasingly significant, eventually dominating the SMBHB orbital evolution \citep{Quinlan_1996,Sesana_2008}.
Qualitatively, this transition occurs when the enclosed stellar mass within the SMBHB orbit becomes comparable to the satellite's mass, at 
\begin{equation}\label{eq:R_smbhb}
\begin{aligned}
    \frac{\Rsmbhb}{\Rh}&\approx \lrp{\Mbs}{\Mbh}{1/\l(3-\gamma\r)}\\
    &\approx2.5\times10^{-2}\lrp{\Mbs/\Mbh}{10^{-2}}{4/5}.
\end{aligned}
\end{equation}

The SMBHB can eventually merge if it reaches sufficiently small separations for GW emission \citep{Peters_1964} to drive coalescence within a Hubble time, which we approximate as $10\Gyr$. This results in a characteristic distance of 
\begin{equation}\label{eq:R_gw}
    \frac{R_{\rm GW}}{\Rh}\approx 10^{-3}\lrp{\Mbs}{10^6\Msun}{1/4}.
\end{equation}
Such binaries can be prominent low-frequency GW sources, detectable by pulsar timing arrays \citep{PTA_2019} or LISA \citep{LISA_Amaro_2023}, depending on their masses.

However, the final fate of the binary, namely, the fraction of systems that coalesce rather than stall at finite separations, remains largely uncertain.
As an SMBHB hardens through slingshot encounters,
it erodes the stellar cusp and depletes the population of orbits that strongly interact with it \citep{Milosavljevic_2001,Merritt_2006,Sesana_2008}. 
If this population is not sufficiently replenished, hardening becomes inefficient before the binary reaches $R_{\rm GW}$. This is known as the ``final parsec problem'' \citep{Milosavljevic_2003}.

Nonetheless, following mergers, especially major ones, a triaxial stellar potential develops and may sustain a sufficient hardening rate, thanks to its much greater supply of orbits that can interact with the SMBHB \citep{Merritt_2004,Vasiliev_2015,Sesana_2015,Gualandris_2017,Lezhnin_2019}. 
This mechanism may be less effective in minor mergers, which produce weaker triaxiality \citep{Khan_2012}, and the binary may already stall at relatively large separations, $R\sim 0.1\Rh$ \citep{Dosopoulou_2017}.
Massive perturbers, such as molecular clouds, may also replenish these interacting orbits more efficiently than two-body scattering, thus accelerating the hardening \citep{Perets_2008}.

\subsection{Loss cone overview}\label{sec:lc_intro}
An SMBH consumes objects that pass too close to it.
Orbits leading to such destructive encounters occupy a region of phase space known as the loss cone.
The loss cone boundary, characterized by a critical angular momentum $J_{\rm lc}$, depends on the SMBH mass and spin, as well as the nature of the orbiting object, whether a star, compact object, or binary.

Below, we briefly outline the processes that set the rate at which objects enter the loss cone \citep[for detailed reviews, see][]{Merritt_2013_lc,Alexander_2017,Stone_2020} and the resulting TDE and binary disruption rates (\S\ref{sec:tde_intro} and \S\ref{sec:hills_intro}, respectively). 

The consumption rate, $\Gamma_{\rm lc}$, is set by how the loss cone is refilled \citep{Lightman_1977,Magorrian_1999}.
This can be done in two qualitatively different ways, depending on the angular momentum change per orbit, $\Delta J$, relative to the angular momentum at the loss cone boundary.
Considering diffusion in angular momentum by weak two-body scatterings, we denote
\begin{equation}
    \mathcal{Q}=\l(\frac{\Delta J}{J_{\rm lc}}\r)^2\approx\frac{P\l(r\r)}{\ttb\l(r\r)\RJ{r}},
\end{equation}
where $P\l(r\r)$ is the orbital period, $\mathcal{R}$ is the relative size of the loss cone,
\begin{equation}\label{eq:RJ}
    \RJ{r}=\lrp{J_{\rm lc}}{J_c\l(r\r)}{2},
\end{equation}
with $J_c\l(r\r)$ the angular momentum of a circular orbit and $\ttb$ the relaxation timescale\footnote{Here we assume that stars are the dominant scatterers, as expected near $\sim\rh$. Deeper within the cusp, stellar-mass black holes, with mass $m_\bullet$, accumulate and can dominate the scatterings \citep[see][]{Rom_2025}. This reduces the relaxation timescale only by a factor of $\l(\ms/m_\bullet\r)^{1/2}$, and therefore we neglect this effect to simplify the derivation.} \citep{Binney_Tremaine},
\begin{equation}\label{eq:T_rlx}
\begin{aligned}
    \ttb&\approx\frac{0.3\sigma^3}{G^2\ms\rho(r)\log\Lambda_\star},
\end{aligned}
\end{equation}
where $\log\Lambda_\star\approx \log\l(\Mb/\ms\r)\approx15$
is the Coulomb logarithm.

In the empty loss cone limit, $\mathcal{Q}\ll1$, stars slowly diffuse into the loss cone, and those entering it are unavoidably destroyed.
The consumption rate is then set by the relaxation timescale,
\begin{equation}\label{eq:empty_lc}
\begin{aligned}
\Gamma_{\rm empty}&\l(r\r)\approx\frac{\Ns\l(r\r)}{\ttb\l(r\r)\log\l[1/\RJ{r}\r]}\\
&\approx\Gamma_{\rm empty}\l(\rh\r)\times\left\{\def\arraystretch{1}\begin{tabular}{@{}l@{\quad}l@{}}
        $\l(r/\rh\r)^{9/2-2\gamma}$ & $r\lesssim \rh$, \\
        $\l(r/\rh\r)^{-1}$ & $r\gtrsim\rh$,
        \end{tabular}\right.
\end{aligned}
\end{equation}
where $N_\star\l(r\r)$ is the number of stars in a logarithmic radial bin.

In the opposite, full loss cone limit, $\mathcal{Q}\gg1$, stars enter and exit the loss cone multiple times along their orbit.
Consequently, the rate is set by the loss cone size, with all stars within it consumed once per orbital period,
\begin{equation}\label{eq:full_lc}
\begin{aligned}
    \Gamma_{\rm full}&\l(r\r)=\frac{\Ns\l(r\r)}{P\l(r\r)}\RJ{r}\\
    &\approx\Gamma_{\rm full}\l(\rh\r)\times\left\{\def\arraystretch{1}\begin{tabular}{@{}l@{\quad}l@{}}
        $\l(r/\rh\r)^{1/2-\gamma}$ & $r\lesssim \rh$, \\
        $\l(r/\rh\r)^{-2}$ & $r\gtrsim\rh$.
        \end{tabular}\right.
\end{aligned}
\end{equation}

The scalings of the consumption rates in the empty and full loss cone limits, Eqs.~(\ref{eq:empty_lc}) and (\ref{eq:full_lc}), imply that the rate peaks at a characteristic distance, $r_c=\min\l\{\rh,r_\mathcal{Q}\r\}$, where 
\begin{equation}\label{eq:rQ}
\begin{aligned}   
    \frac{\rQ}{\rh}&\approx\l(0.7\frac{\Mb}{\Msun}\frac{\rlc}{\rh}\r)^{1/\l(4-\gamma\r)},
    \end{aligned}
\end{equation}
is the transition radius between the full and empty loss cone regimes, defined as $\mathcal{Q}\l(r_\mathcal{Q}\r)\approx\log\l[1/\RJ{r_\mathcal{Q}}\r]$.
The total consumption rate can then be approximated as $\Gamma_{\rm lc}\approx\Gamma_{\rm empty}\l(r_c\r)$.

\subsubsection{TDE rate}\label{sec:tde_intro}
The loss cone for a star orbiting an SMBH is set by the tidal radius,
\begin{equation}\label{eq:r_lc}
    \rlc\approx \Rs\lrp{\Mb}{\ms}{1/3},
\end{equation}
within which the SMBH's tidal force overcomes the star's self-gravity \citep{Hills_1975,Rees_88}.

The TDE rate is then\footnote{To estimate the empty loss cone rate, we set, in Eq.~(\ref{eq:empty_lc}), $\log\l[1/\RJ{r_c}\r]\approx\log\Lambda_\star$.}
\begin{equation}\label{eq:rate_tde_iso}
\begin{aligned}
    \GamIso\approx 5\times10^{-5}\pyr\lrp{\Mb}{7\times10^5\Msun}{\xi}, 
\end{aligned}
\end{equation}
where $\xi=-1/4$ for $\Mb\gtrsim7\times10^5\Msun$ and $\xi=13/108$ for lower masses. 
In the former, the rate is dominated by stars near the radius of influence, while in the latter it peaks within the sphere of influence at $\rQ\lesssim\rh$ (Eq.~\ref{eq:rQ}).

The scaling of the TDE rate with SMBH mass, Eq.~(\ref{eq:rate_tde_iso}), relies on the $\Mb\propto\sigin^4$ relation and the assumed stellar distribution (Eq.~\ref{eq:rho}).
Both are highly uncertain for IMBHs, leading to substantial uncertainty in their TDE rate, as further discussed in \S\ref{sec:imbh}.

\subsubsection{Binaries \& the Hills mechanism}\label{sec:hills_intro}
Analogously to tidal disruption of single stars, stellar binaries can be separated by the SMBH's tidal force through the Hills mechanism \citep{Hills_1988}. 
Typically, one star remains bound to the SMBH while the other is ejected, potentially becoming a hypervelocity star \citep[HVS;][]{Yu_2003,SKR_2010}.
The corresponding loss cone boundary is
\begin{equation}\label{eq:r_lcb}
    \rlcb\approx \ab\l(\frac{\Mb}{\mb}\r)^{1/3},
\end{equation}
where $\ab$ and $\mb$ are the binary semimajor axis and total mass, respectively. 
The captured star is left on a highly eccentric, tightly bound orbit, with a pericenter distance $r_p\approx \rlcb$ and a semimajor axis $a\approx\ab\l(\Mb/\mb\r)^{2/3}$.

For simplicity, we consider equal solar-mass binaries and a logarithmically uniform binary semimajor axis distribution (\"{O}pik's law), with $\fb$ the binary number fraction per logarithmic semimajor axis bin. 
We adopt as a fiducial value $\fb= 3.5\times10^{-2}$, corresponding to a total binary fraction of $\approx0.5$ for field binaries with semimajor axes ranging from contact binaries, $\ab\sim10^{-2}\AU$, up to $\ab\sim10^4\AU$.  

The Hills rate is set by scattering of binaries onto highly eccentric orbits. 
Their larger loss cone, relative to that of single stars, remains empty out to larger distances, so the Hills rate peaks around $\sim \rh$, and, per logarithmic semimajor axis bin, is\footnote{As for the TDE rate, we approximate the logarithmic factor in the empty loss cone rate (Eq.~\ref{eq:empty_lc}) as a constant, neglecting its dependence on the binary semimajor axis.}
\begin{equation}\label{eq:rate_hills_iso}
\begin{aligned}
    \GamHIso&\approx \fb\Gamma_{\rm empty}\l(\rh\r)\\
    &\approx2\times10^{-6}\pyr\lrp{\Mb}{10^6\Msun}{-1/4}.
\end{aligned}
\end{equation}

The larger binary loss cone allows the Hills rate to be significantly enhanced by mechanisms that efficiently refill it beyond the radius of influence, e.g., scattering by massive perturbers \citep{Perets_2007} or chaotic orbits in axisymmetric potentials \citep{Penoyre_2025}.

The Hills rate also depends on the surviving binary population, as encounters with surrounding stars in dense galactic centers evaporate them on a timescale \citep{Binney_Tremaine}
\begin{equation}\label{eq:T_ev}
\begin{aligned}
    \tev&\approx \frac{0.06\mb\sigma}{G\Msun\rho\l(r\r) \ab\log\Lambda_b},
\end{aligned}
\end{equation}
where $\log\Lambda_b\approx\log\l[\l(\Mb/\Msun\r)\times\l(\ab/r\r)\r]\approx 2$. 

Requiring an evaporation timescale longer than the Hubble time gives an estimate of the maximum semimajor axis of binaries that survive at a given distance,
\begin{equation}\label{eq:ab_ev}
\begin{aligned}   
    \abmax\approx& 0.14\AU\lrp{\Mb}{10^6\Msun}{3/4}\\
    &\times\left\{\def\arraystretch{1}\begin{tabular}{@{}l@{\quad}l@{}}
        $\l(r/\rh\r)^{\gamma-1/2}$ & $r\lesssim \rh$, \\
        $\l(r/\rh\r)^{2}$ & $r\gtrsim\rh$.
        \end{tabular}\right.
    \end{aligned}
\end{equation}

\section{Tidal loss cone refilling}\label{sec:tides}
The host tidally torques stars orbiting the satellite with semimajor axes $\sim r$, inducing a typical angular momentum change per orbit of
\begin{equation}\label{eq:del_J}
    \Delta J_{\rm tide}\sim \frac{GM_h\l(<R\r)r^2}{R^3}P\l(r\r).
\end{equation}

At the tidal stripping radius (Eq.~\ref{eq:r_ts}), $\Delta J_{\rm tide}\sim J_c$, corresponding to an order unity fractional change for circular orbits.
Filling the loss cone requires a much smaller perturbation, $\Delta J_{\rm tide}\sim J_{\rm lc}$. 
Therefore, tides can effectively fill the loss cone from the tidal stripping radius, $\rts$, down to a critical distance, $\rtc$, given by
\begin{equation}\label{eq:r_tc}
\begin{aligned}
    \frac{\rtc}{R}&\approx \l\{\frac{M_s\l(\leq \rtc\r)}{M_h\l(\leq R\r)}\r\}^{1/3}\RJ{\rtc}^{1/6},
\end{aligned}
\end{equation}
which can be approximated as
\begin{equation}\label{eq:r_tc2}
    \frac{\rtc}{\rh}\approx \left\{\def\arraystretch{1}\begin{tabular}{@{}l@{\quad}l@{}}
    $\left(\RJ{\rh}/q\right)^{1/7}\left(R/\Rh\right)^{6/7}$ & $R\ll \Rh$, \\
    $\left(\RJ{\rh}/q\right)^{1/6}\left(R/\Rh\right)^{2/3}$ & $R\gg\Rh$, \\
    \end{tabular}\right.
\end{equation}
where $q=\Mbs/\Mbh$.

We thus estimate the TDE rate induced by the host's tides as
\begin{equation}\label{eq:rate_tde_tide}
    \GamTid\approx\Gamma_{\rm full}\l(\rtc\r),
\end{equation}
shown by the blue curve in Fig.~(\ref{fig:1}). For reference, the horizontal yellow line corresponds to its isolated rate (Eq.~\ref{eq:rate_tde_iso}). 

At large separations, where $R\gg\Rh$ and $\rtc\gg\rh$, the tidally driven TDE rate is negligible relative to the isolated one. 
Using Eqs.~(\ref{eq:r_tc2}) and (\ref{eq:rate_tde_tide}), this rate is given by
\begin{equation}\label{eq:rate_tde_tide1}
\begin{aligned}  
    \GamTid&\l(R\gg\Rh\r)\approx 2\times10^{-6}\pyr\\
    &\times\lrp{\Mbh}{10^8\Msun}{-1/3}\lrp{\Mbs}{10^6\Msun}{35/36}\\
    &\quad\times\lrp{R}{100\Rh}{-4/3}.
    \end{aligned}
\end{equation}

Tides take over as the dominant driver of TDEs once $\rtc/\rh\approx \l[\Mbs/\l(7\times10^5\Msun\r)\r]^{5/12}$. 
This corresponds to a host-satellite separation of 
\begin{equation}\label{eq:R_tide}
    R_{\rm tide}\approx100\pc\lrp{\Mbh}{10^8\Msun}{1/4}\lrp{\Mbs}{10^6\Msun}{11/12}.
\end{equation}
For lower mass satellites, with $\Mbs\lesssim7\times10^5\Msun$, the tidally driven TDE rate dominates only once $\rtc\approx \rQ\leq\rh$ (see Eq.~(\ref{eq:rQ}) and its following discussion), modifying the scaling of $R_{\rm tide}$ given in Eq.~(\ref{eq:R_tide}).

When the satellite lies well within the host's sphere of influence, the tidally driven TDE rate dominates and is given by
\begin{equation}\label{eq:rate_tde_tide2}
\begin{aligned}  
\GamTid&\l(R\ll\Rh\r)\approx3\times10^{-4}\pyr\lrp{R}{\Rh}{-15/14}\\
    &\times\lrp{\Mbh}{10^8\Msun}{-5/28}\lrp{\Mbs}{10^6\Msun}{19/24},
    \end{aligned}
\end{equation}
reaching $\approx 10^{-2}\pyr$ at $\Rsmbhb\approx 0.3\pc$ (Eq.~\ref{eq:R_smbhb}).

Our estimated rates are qualitatively consistent with studies of secular KL dynamics and chaotic orbits around tight SMBHBs (at subparsec separations), both for the satellite \citep[e.g.,][]{Li_2015,Mockler_2023,Melchor_2025} and the host \citep[e.g.,][]{Ivanov_2005,Chen_2009,Chen_2011,Li_2017,Li_2019}, as discussed in \S\ref{sec:host}.
A similar approach was adopted by \cite{Liu_2013}, who incorporated companion-induced tidal torques and capped the TDE rate at its full loss cone value. 
They limited their analysis to separations beyond the host's sphere of influence and found a TDE rate scaling as $\Gamma\propto R^{-5/7}$ \citep[see Eqs.~(15) and (16) of][]{Liu_2013}, consistent with our derivation in an intermediate regime\footnote{In this limit, $\rtc\propto R^{4/7}$ (Eq.~\ref{eq:r_tc}), and so $\GamTid\propto \rtc^{1/2-\gamma} \propto R^{-5/7}$.} where $\rtc\lesssim\rh$ and $R\gtrsim\Rh$.
Our Eqs.~(\ref{eq:rate_tde_tide1}), (\ref{eq:rate_tde_tide2}), together with Eq.~(\ref{eq:rate_tde_host}) for the host, additionally describe large and small separations.

\subsection{Impact on the Host}\label{sec:host}
While the satellite's tidal influence on host stars is analogous, with the roles of $M_h$ and $M_s$ swapped in Eqs.~(\ref{eq:del_J}) and (\ref{eq:r_tc}), there are a couple of qualitative differences.
First, the host's more massive SMBH is limited in its ability to tidally disrupt stars. 
To estimate the total stellar consumption rate, we approximate the loss cone size using the Schwarzschild radius,
\begin{equation}\label{eq:R_lch}
    \Rlch\approx \frac{2G\Mbh}{c^2},
\end{equation}
which exceeds the tidal radius of a solar-type star for $\Mbh\gtrsim10^8\Msun$ \citep{Hills_1975}.
The precise boundary between observable TDEs and direct plunges depends on the SMBH's spin, the stellar type and orbital orientation \citep{Mummery_2024b}.

Second, while the host's tides can produce angular momentum
changes of order $\Delta J_{\rm tide}\sim J_{c}$ near the tidal stripping radius, the changes induced by the satellite are bounded by
\begin{equation}\label{eq:Qmax}
    \Qmax=\frac{\Delta J_{\rm tide}\l(R\r)}{J_{\rm lc}}\approx\frac{M_s\l(<\rts\r)/M_h\l(<R\r)}{\RJ{R}^{1/2}},
\end{equation}
where $\mathcal{R}$, as defined in Eq.~(\ref{eq:RJ}), is evaluated with respect to the host's loss cone (Eq.~\ref{eq:R_lch}).

At small separations, the relative size of the loss cone increases, and the satellite's perturbations may not suffice to fill it.
The host's consumption rate is therefore
\begin{equation}\label{eq:rate_tde_host}
    \GamTidh\approx\left\{\def\arraystretch{1}\begin{tabular}{@{}l@{\quad}l@{}}
        $\Gamma_{\rm full}\l(\Rtc\r)$ & $\Qmax\geq1$, \\
        $  \Qmax\Gamma_{\rm full}\l(R\r)$ & $\Qmax<1$, \\
        \end{tabular}\right.
\end{equation}
where $\Rtc$ is the critical distance down to which the host's loss cone is full (the equivalent of the satellite's $\rtc$ in Eq.~\ref{eq:r_tc}), satisfying
\begin{equation}
\begin{aligned}
\frac{\Rtc}{R}&=\lrp{M_h\l(<\Rtc\r)}{M_s\l(<\rts\r)}{1/3}\RJ{\Rtc}^{1/6},
\end{aligned}
\end{equation}
which is roughly given by
\begin{equation}
    \frac{\Rtc}{\Rh}\approx \left\{\def\arraystretch{1}\begin{tabular}{@{}l@{\quad}l@{}}
    $\l(\RJ{\Rh}/q^2\r)^{1/7}\left(R/\Rh\right)^{6/7}$ & $R\ll \Rh$, \\
    $\l(\RJ{\Rh}/q^{3/2}\r)^{1/6}\left(R/\Rh\right)^{2/3}$ & $R\gg\Rh$. \\
    \end{tabular}\right.
\end{equation}

For $\Qmax\gg1$, the consumption rate at large separations is
\begin{equation}\label{eq:rate_tde_host_1}
\begin{aligned}  
    \GamTidh&\l(R\gg\Rh\r)\approx 2\times10^{-5}\pyr\\
    &\times\lrp{\Mbh}{10^8\Msun}{7/12}\lrp{\Mbs}{10^6\Msun}{1/2}\\
    &\quad\times\lrp{R}{100\Rh}{-4/3},
    \end{aligned}
\end{equation}
 and within the host's sphere of influence
\begin{equation}
\begin{aligned}  
\GamTidh&\l(R\lesssim\Rh\r)\approx2\times10^{-3}\pyr\lrp{R}{\Rh}{-15/14}\\
    &\times\lrp{\Mbh}{10^8\Msun}{45/56}\lrp{\Mbs}{10^6\Msun}{5/14}.
    \end{aligned}
\end{equation}

Once $\Qmax\approx1$, or, equivalently, $\Rtc\approx R$, the satellite's tides can no longer maintain a full loss cone. This occurs at host-satellite separations below 
\begin{equation}
    \frac{R_{\bar{\mathcal{Q}}}}{\Rh}\approx 2\times10^{-2}\lrp{\Mbh}{10^8\Msun}{5/2}\lrp{\Mbs}{10^6\Msun}{-2},
\end{equation}
and the consequent consumption rate is a fraction $\Qmax$ of the full loss cone rate,
\begin{equation}
\begin{aligned}  
\GamTidh\l(R\lesssim R_{\bar{\mathcal{Q}}}\r)\approx& 0.2\pyr\lrp{\Mbs}{10^6\Msun}{}\\
&\times\lrp{R}{2\times10^{-2}\Rh}{-3/4}.
    \end{aligned}
\end{equation}

More generally, in this regime, $\Qmax\propto R^{1/2}$ and so $\GamTidh\propto R^{1-\gamma}$ (see Eqs.~\ref{eq:Qmax} and \ref{eq:rate_tde_host}), in agreement with previous estimates based on secular KL dynamics (e.g., Eq.~(80) in \citealt{Ivanov_2005} and Eq.~(37) in \citealt{Chen_2011}).

\subsection{Enhanced binary disruption rate}
The tidally filled loss cone for stellar binaries similarly leads to their enhanced disruption rate.
For a binary bound to the satellite, with semimajor axis $\ab$, the critical distance $\rtcb$ at which its loss cone becomes full is given by Eq.~(\ref{eq:r_tc}), with $\mathcal{R}$ evaluated using the binary loss cone (Eq.~\ref{eq:r_lcb}) rather than the single-star tidal radius (Eq.~\ref{eq:r_lc}).

The resulting Hills rate is then
\begin{equation}
\begin{aligned}
    \GamHTid\approx\Gamma_{\rm full}\l(\rtcb\r)\approx\fb\frac{\ab}{\Rsun}\GamTid,
    \end{aligned}
\end{equation}
where, here, $\GamTid$ is the full loss cone TDE rate (Eq.~\ref{eq:rate_tde_tide}) evaluated at $\rtcb$, $\fb$ is the binary fraction, and the factor $\l(\ab/\Rsun\r)$ accounts for the larger loss cone of binaries compared to single stars.

The tidally induced Hills rate is thus dominated by the widest available binaries, with semimajor axes $\ab\sim\abmax$ (Eq.~\ref{eq:ab_ev}), unlike the isolated case, where the rate is roughly independent of the binary semimajor axis (Eq. \ref{eq:rate_hills_iso}). 

However, the increase of the full loss cone rate towards smaller distances (Eq.~\ref{eq:full_lc}) is balanced by the tighter binaries that can survive there (Eq.~\ref{eq:ab_ev}). 
This leads to a roughly constant disruption rate
\begin{equation}\label{eq:rate_hills_const}
\begin{aligned}
    \GamHTidP
    &\approx5\times10^{-5}\pyr\lrp{\Mbs}{10^6\Msun}{4/3},
\end{aligned}
\end{equation}
which is greater than the isolated one (Eq.~\ref{eq:rate_hills_iso}) by a factor of
\begin{equation}\label{eq:eps_hills}
\begin{aligned}
    \frac{\GamHTidP}{\GamHIso}
    \approx30\lrp{\Mbs}{10^6\Msun}{19/12}. 
\end{aligned}
\end{equation} 

For binaries with a given semimajor axis $\ab$, the disruption rate initially increases as the host's tides fill the binary loss cone at progressively smaller radii.
The rate reaches its maximum value, Eq.~(\ref{eq:rate_hills_const}), once the loss cone becomes full down to the minimum radius where these binaries survive evaporation 
(obtained by inverting Eq.~\ref{eq:ab_ev}).
The rate then remains approximately constant until tidal stripping terminates the supply of such binaries. 

\begin{figure*}
    \centering
    \includegraphics[width=\textwidth]{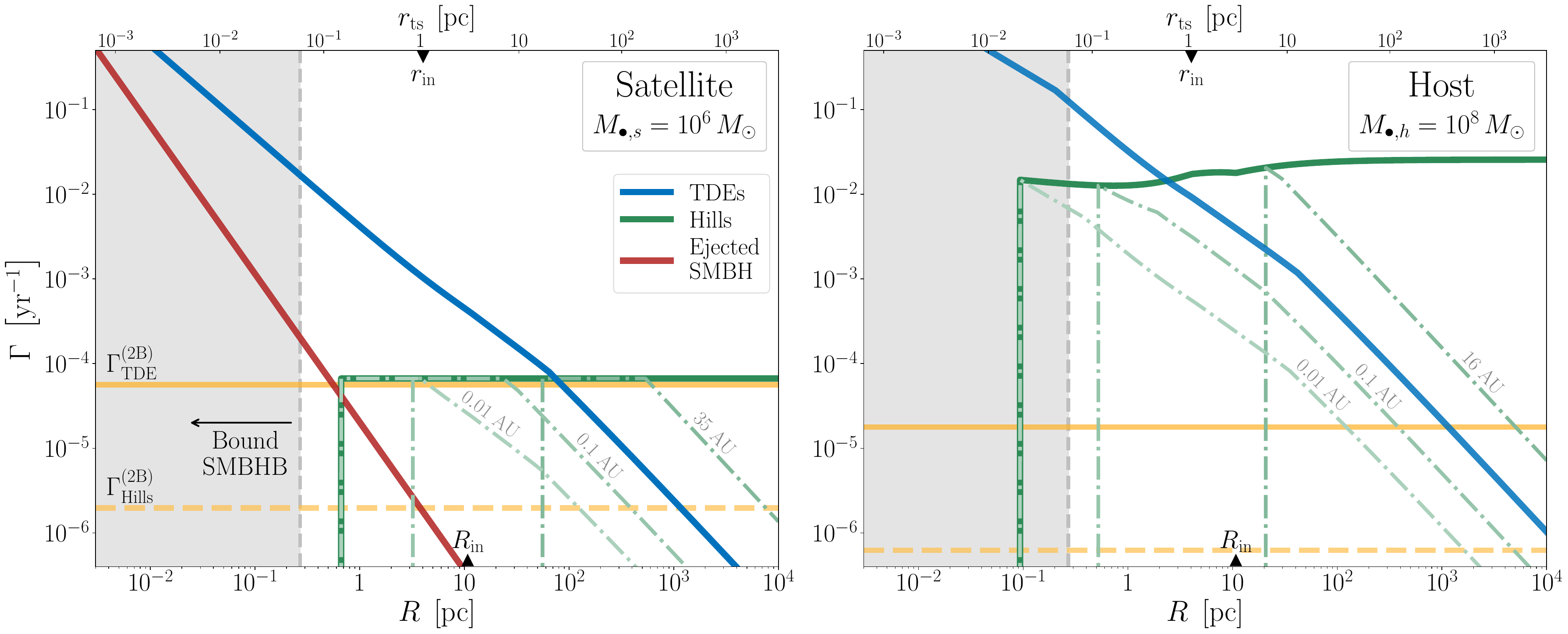}
    \caption{Stellar consumption rates as a function of host-satellite separation. 
    {\bf Left panel}: rates for the satellite SMBH, $\Mbs=10^6\Msun$. 
    The yellow lines show the TDE rate (solid; Eq.~\ref{eq:rate_tde_iso}) and Hills binary disruption rate (dashed; Eq.~\ref{eq:rate_hills_iso}) for an isolated galaxy with this SMBH mass.
    The consumption rates driven by the host's tides are shown in blue for TDEs and green for binary disruptions. 
    The faint dash-dotted green curves show the disruption rate for binaries with semimajor axes indicated on the plot. 
    These rates saturate at a constant value independent of the binary semimajor axis (Eq.~\ref{eq:rate_hills_const}).
    For comparison, we show the TDE rate from ambient stars deflected into the loss cone  (Eq.~\ref{eq:rate_wand_cap}) of an SMBH ejected from the host center at $\vrel=2.5\times10^3\kms$. The rate from its retained bound cusp is $\sim10^{-8}\pyr$ (Eq.~\ref{eq:rate_wand_bound}), below the plotted range.
    The gray shaded region marks separations where the SMBHs form a bound binary (Eq.~\ref{eq:R_smbhb}). 
    The upper x-axis presents the satellite's tidal stripping radius. 
    Black triangles mark the radii of influence of the satellite and host SMBHs, $\rh$ and $\Rh$, respectively.
    {\bf Right panel}: rates for the host SMBH, $\Mbh=10^8\Msun$, with isolated and tidally driven rates represented as in the left panel.
    Here the stellar loss cone is set by the SMBH's Schwarzschild radius rather than the tidal radius. 
    Only a small fraction of these events may produce observable flares, depending on the SMBH spin, stellar types, and orbital orientations.
    The Hills rate remains below its saturated value since the satellite cannot fill the binary loss cone at small separations (Eq.~\ref{eq:rate_hills_host}).}
    \label{fig:1}
\end{figure*}

The evolution of the overall Hills rate is illustrated by the solid green curve in Fig.~(\ref{fig:1}), while the faint dash-dotted green curves show the rates for $a_b=0.01\AU$ (contact binaries), $a_b=0.1\AU$, and $a_b\approx35\AU$ (or $16\AU$ for the host). 
The last value corresponds to the widest binary whose captured star remains within the SMBH's sphere of influence.
The isolated rate is shown by the horizontal dashed yellow line.

Within the satellite's radius of influence, the widest surviving binaries allowed by our evaporation criterion, $\tev\l(\ab\r)\approx10\Gyr$, approach the hard-soft boundary.
They may therefore survive longer against evaporation than estimated by Eq.~(\ref{eq:T_ev}), although subsequent hardening, mergers and collisions can reduce their abundance \citep{Stephan_2016,Stephan_2019,Dodici_2026}.

The surviving binary population in this region is therefore uncertain.
In Fig.~(\ref{fig:1}), we adopt a simplified prescription, sharply truncating the binary disruption rate once our naive estimate of the widest surviving binaries corresponds to contact binaries.

For host stellar binaries, the limited tidal torque exerted by the satellite may suppress the disruption rate below its saturated value (Eq.~\ref{eq:rate_hills_const}) by a factor $\Qmax$ (Eq.~\ref{eq:Qmax}), evaluated for the loss cone of binaries with semimajor axis $\sim\abmax$, yielding
\begin{equation}\label{eq:rate_hills_host}
\begin{aligned}
    \GamHTidh
    &\approx\GamHTidP\times\min\l\{1,\Qmax\r\},
\end{aligned}
\end{equation}
where, here $\GamHTidP$, Eq.~(\ref{eq:rate_hills_const}), is evaluated with $\Mbh$ in place of $\Mbs$.
Achieving the maximal Hills rate requires an SMBH mass ratio of $\l(\Mbs/\Mbh\r)\gtrsim2\times10^{-2}\l[\Mbh/\l(10^8\Msun\r)\r]^{13/60}$.

\subsubsection{Hypervelocity stars and repeating TDEs}
The enhanced Hills rate could produce a larger population of HVSs. 
This distinctive population, originating from satellite SMBHs, may be preferentially oriented along a satellite's eccentric orbit\footnote{As suggested for the observed overdensity of HVSs toward the constellation Leo in the MW, which may have originated in the Large Magellanic Cloud \citep{Han_2025}.}.
Additionally, the stars can be ejected from the outskirts of the host galaxy, requiring somewhat lower velocities to escape. 
Nonetheless, the prospects for observing any signature of such stars appear generally unfavorable, although it may contribute to the HVSs in the outskirts of the Milky Way \citep[MW; see][exploring HVS production by tidal stripping of MW satellites rather than the Hills mechanism considered here]{Teyssier_2009,Abadi_2009,Piffl_2011}.

In parallel, the captured binary component, typically injected onto a tightly bound, highly eccentric orbit (see \S\ref{sec:hills_intro}), may subsequently be scattered towards its tidal radius.
These stars can therefore produce short-orbital-period TDEs, unlike typical TDEs originating from much wider orbits (with semimajor axes $\sim\rh$ and orbital periods $\sim10^5~{\rm yr}$). 
Partial disruptions may then produce repeating flares on observationally relevant timescales of order years \citep{Cufari_2022,Hinkle_2024b,Rom_2026}.
Several candidate repeating partial TDEs have been identified so far \citep[see review by][]{Arcavi_2026}. 

Considering binaries tight enough for the captured star to remain within the sphere of influence, with semimajor axes $\ab\lesssim35\AU\l[\Mbs/\l(10^6\Msun\r)\r]^{-1/6}$, the Hills rate reaches its maximum at host-satellite separations $R/\Rh\lesssim50$, for our fiducial parameters.
Progenitors of observable repeating partial TDEs require much tighter binaries, with  
$\ab\lesssim0.1\AU\l[\Mbs/\l(10^6\Msun\r)\r]^{-1/3}\l[P_{\rm cap}/\l(10~{\rm yr}\r)\r]^{2/3}$, where $P_{\rm cap}$ is the captured star's orbital period.

In the isolated, steady-state case, the spTDE rate from captured stars is set by their injection rate, $\Gamma_{\rm spTDE}\sim \GamHIso$ \citep{Rom_2026}.
In the minor merger scenario, the maximum Hills rate (Eq.~\ref{eq:rate_hills_const}) significantly exceeds the isolated one, but is sustained for relatively short periods of $\sim1\Myr$, for the relevant tight binaries.

Reaching the corresponding steady-state rate, suggesting $\Gamma_{\rm spTDE}\sim\GamHTidP$, requires that the captured stars efficiently diffuse into the loss cone before they are stripped as the satellite inspirals;
if the angular momentum diffusion timescale is longer than the typical satellite residence time, the resulting spTDE rate can be exponentially suppressed.

For two-body scattering, the timescale for the angular momentum of an eccentric orbit, with semimajor axis $a$ and pericenter $r_p$, to change by order of itself is $T^{J}_{\rm 2B}\approx (2r_p/a)\ttb\l(a\r)$. 
Although the captured stars typically have high initial eccentricities (see \S\ref{sec:hills_intro}), with $r_p/a\sim10^{-2}\l[\Mb/\l(10^6\Msun\r)\r]^{-1/3}$, the diffusion timescale usually remains longer than $\sim1\Myr$, suggesting that the spTDE rate would not reach its steady-state level. 

However, resonant relaxation may shorten the angular momentum diffusion timescale for these tightly bound orbits \citep{RauTre96,Rauch_1998,Bar_or_2018}, potentially increasing the rate at which captured stars reach their tidal radius. 
Additionally, disruption of nearly contact binaries may contribute more promptly, as they deposit stars close to the tidal radius, allowing them to diffuse into the loss cone more readily. 

\section{Observational implications}\label{sec:obs}
For a fixed disrupting SMBH mass, the TDE rate in satellites relative to the isolated TDE rate (Eq. \ref{eq:rate_tde_iso}),  per logarithmic bin in host-satellite separation and host SMBH mass, is
\begin{equation}\label{eq:F_offset}
\begin{aligned}
    \Foff \approx \fsat \Psat\epsat,
\end{aligned}
\end{equation}
where
$\fsat\l(\Mbs,\Mbh\r)$ is the satellite-to-central ratio for SMBHs of mass $\Mbs$, counting satellites inside the host virial radius, see \S\ref{sec:obs_f},
$\Psat\l(R,\Mbs,\Mbh\r)$ is the satellite radial probability density, see \S\ref{sec:obs_P}, 
and $\epsat\l(R,\Mbs,\Mbh\r)$ is the relative tidal enhancement of the TDE rate, averaged over the local residence time. 

We estimate the tidal enhancement of the TDE rate $\epsat$ from  Fig.~(\ref{fig:1}). 
At large SMBH separations, the rate remains at its isolated value (solid yellow line), so $\epsat\approx1$. 
Below $\sim100\pc$ for our fiducial parameters, the host's tidal torques dominate loss cone refilling, increasing the TDE rate by orders of magnitude (solid blue line; see \S\ref{sec:tides}). 
However, this high rate depletes its own stellar reservoir, limiting the increase in $\epsat$.

We therefore define
\begin{equation}\label{eq:eps_tde}
\begin{aligned}
    \epsat=\frac{\max\l\{\GamIso,\GamTid\r\}}{\GamIso}\mathcal{T}_{\rm dep},
\end{aligned}
\end{equation} 
where $\GamIso$ is the isolated TDE rate (Eq.~\ref{eq:rate_tde_iso}), $\GamTid$ is the tidally induced rate (Eq.~\ref{eq:rate_tde_tide}), and
\begin{equation}\label{eq:tdep}
    \mathcal{T}_{\rm dep}=\frac{1-e^{-\tdf/T_{\rm dep}}}{\tdf/T_{\rm dep}}\approx\min\l\{1,\frac{T_{\rm dep}}{\tdf}\r\},
\end{equation} 
accounts for stellar depletion by TDEs on a characteristic timescale $T_{\rm dep}\approx N_\star(\rtc)/\GamTid$.

\begin{figure}
    \centering
    \includegraphics[width=8.6cm]{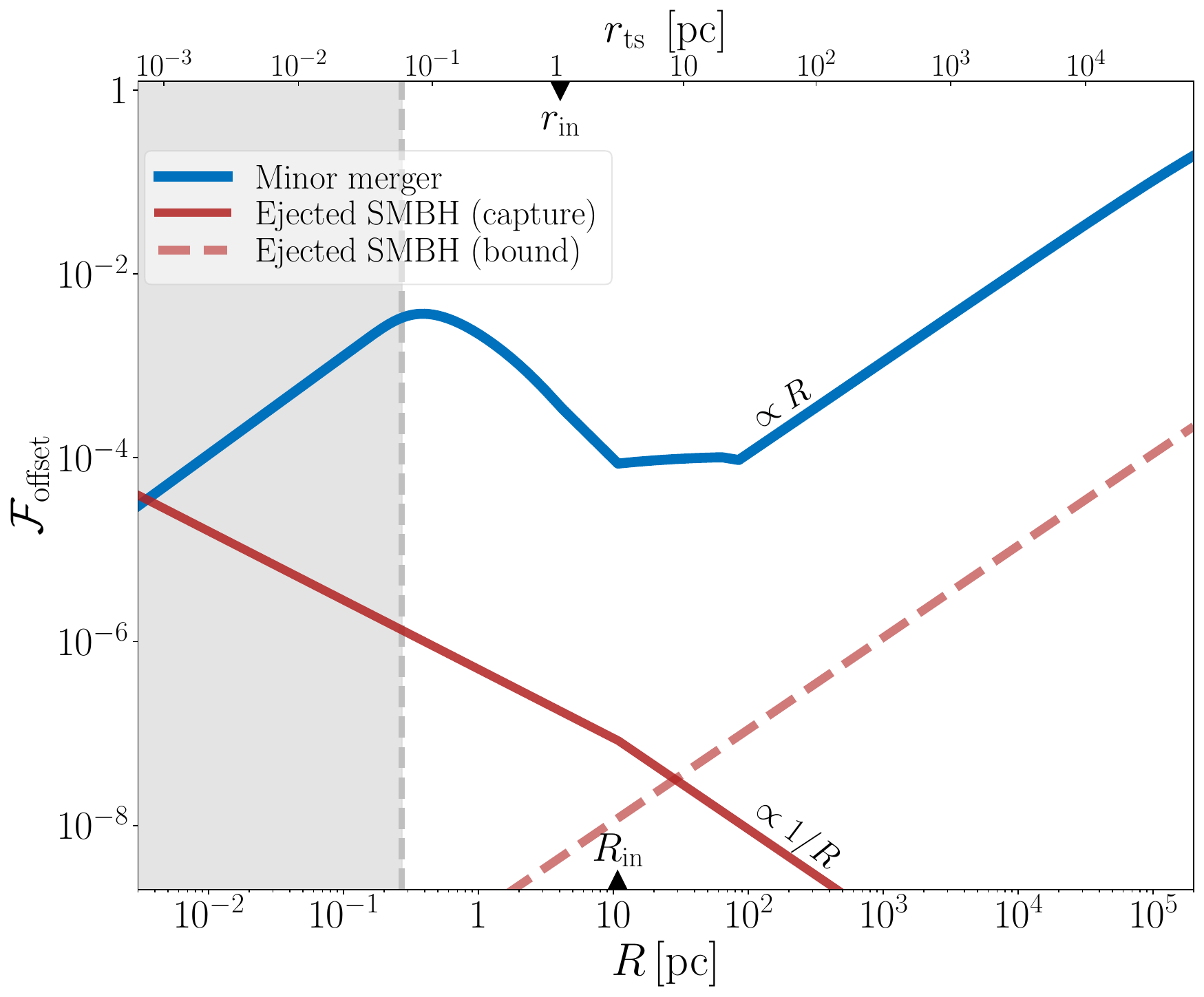}
\caption{TDE radial distribution relative to the standard, central TDE rate, for satellite and host SMBH masses of $\Mbs=10^6\Msun$ and $\Mbh=10^8\Msun$, respectively.
The blue curve shows the minor merger channel, dominated by events at $R\gtrsim1\kpc$, where their number scales roughly linearly with separation. 
Only $\lesssim1\%$ of events occur within a few parsecs.
We adopt a fiducial satellite-to-central ratio of $\fsat=0.25$, which sets the overall normalization.
The red curves show the offset TDE rates for an SMBH with mass comparable to $\Mbs$, ejected from the host center at $\vrel=2.5\times10^3\kms$, disrupting ambient host stars (solid) or stars in their retained bound cusp (dashed).
For comparison, we consider here similar numbers of ejected SMBHs and those in merging satellites, although we expect the former to be much less abundant.
}
    \label{fig:2}
\end{figure}

In Fig.~(\ref{fig:2}), we show our model prediction for the satellite TDE distribution,  $\Foff$, adopting a fiducial satellite-to-central fraction of $\fsat=0.25$ (see \S\ref{sec:obs_f}). 
The latter sets the overall normalization relative to central TDEs produced by SMBHs of comparable mass.

At large separations, $R\gtrsim1\kpc$, tidal enhancement is negligible, $\epsat\approx1$, so the TDE distribution follows that of the satellites (see \S\ref{sec:obs_P}), $\Foff\approx\fsat\times\l( R/\Rvir\r)$.
This scaling was previously noted by \cite{Liu_2013}, who estimated the distribution as $\Gamma_{\rm TDE}\tdf$, recovering the approximately linear dependence at large separations.

Once the tidally induced TDE rate starts to dominate, the offset TDE distribution initially becomes shallower, as the increasing TDE rate (Eq.~\ref{eq:rate_tde_tide1}) is roughly balanced by the decreasing DF timescale (Eq.~\ref{eq:Tdf_2}). 
As the satellite enters the host's radius of influence, $\Rh\approx10\pc$, the DF timescale flattens and $\Foff$ rises inwards, peaking at $\approx0.4\pc$.

Below that separation, $\Foff$ declines as the high TDE rate depletes its own stellar reservoir (Eq.~\ref{eq:tdep}).
Thus, only $\lesssim1\%$ of TDEs are expected at separations below a few parsecs, where they would be difficult to resolve as offset events but may leave indirect signatures, e.g., a discrepancy between the SMBH mass estimated from the TDE light curve and that inferred from host galaxy scaling relations \citep[see Fig.~(10) in][]{Mummery_2024}.

Hardening and cusp erosion through three-body encounters (see \S\ref{sec:smbhb}) may modify the shape and amplitude of the subparsec offset TDE distribution beyond our simplified estimate.
Nonetheless, this population likely remains subdominant; faster hardening shortens the residence time, whereas prolonged stalling likely exhausts the available stellar supply.

\subsection{$\fsat$ -- Satellite abundance}
\label{sec:obs_f}
The satellite-to-central ratio, which sets the overall abundance  TDEs in satellites, is currently best constrained from galaxy observations rather than direct SMBH observations. 
Observed galaxy close-pair fractions at projected separations of tens of kiloparsecs range from a few percent to a few tens of percent \citep[e.g.,][]{Ventou_2017,Fuentes_2025}, with more massive hosts tending to have more satellites \citep[e.g.,][]{Wang_2012,xSAGAI_2022} and lower-mass satellites being more abundant \citep[e.g.,][]{Duncan_2019,Suess_2023}.
Cosmological simulations predict substantial populations of wandering SMBHs in massive galaxies \citep[e.g.,][]{Ricarte_2021, Ni_2022}.

The increasing satellite abundance with host mass, combined with the declining abundance of very massive hosts, suggests that offset TDEs are most likely around galaxies with stellar masses of $\sim10^{11}\Msun$, as currently observed \citep{Yao_2025_offset,Guolo_2026}.

Using UniverseMachine \citep[UM;][]{Behroozi_2019}, an empirical model connecting galaxy properties to dark matter halo assembly histories and calibrated to observations, we find the satellite-to-central ratio to be $\fsat\approx0.2-0.3$ for satellites around massive hosts, with stellar masses $\sim10^{11}\Msun$, weakly depending on the satellite mass. 
Here, we count as a satellite every galaxy within the virial radius of a more massive one.
We therefore adopt $\fsat=0.25$ as a fiducial value in Fig.~(\ref{fig:2}).
Integrating across different host masses, the total satellite-to-central fraction increases to about half.

This suggests that TDEs in satellite galaxies may constitute a non-negligible fraction of the entire TDE population, potentially reaching a rate as high as about half the central TDEs one.
As evident from Fig.~(\ref{fig:2}), most of these will be at large separations, of order the virial radius of the host.
The emerging sample of a few offset events among roughly two hundred TDEs in searches targeting galactic centers hints at the offset TDE contribution.
\cite{Stein_2026} place a $90\%$ confidence upper limit of $\sim10\%$ on the rate of clearly off-nuclear TDEs, AT2025abcr-like\footnote{Namely, off-nuclear TDEs with no resolved stellar nucleus at the TDE position and an offset exceeding 1'' from the assigned host galaxy center, typically corresponding to a few kiloparsecs.}, relative to central TDEs, based on their absence from the ZTF Bright Transient Survey \citep[BTS;][]{Fremling_2020,Perley_2020}, which contained 24 TDEs at that time.
This is consistent with our model, suggesting that the rate of off-nuclear TDEs with offsets below $\approx10\kpc$ is a few percent of the central TDE rate.

However, \cite{Stein_2026}'s classification treats a TDE residing at the center of a resolved satellite galaxy as ``central'', even if the galaxy lies within the virial radius of a more massive host.
In models of off-nuclear TDEs associated with minor galaxy mergers, it is useful to compare galaxy scale off-nuclear TDEs to the broader population of TDEs in satellite galaxies, since they are dynamically connected to the smaller offset populations; and, indeed, we expect the larger separation satellites to be more numerous. 

A preliminary cross-match of the BTS catalog, now containing 25 TDEs, with galaxy group catalogs from SDSS \citep{Tinker_2021,Tinker_2022} and 2MRS and 6dFGS \citep{Lim_2017} yields nine matched galaxies. Two of them are satellites at large distances from more massive hosts, AT2025eve \citep{Sheng_2026} and AT2019qiz \citep{Nicholl_2020}, while another one is AT2024tvd \citep{Yao_2025_offset}, a known off-nuclear TDE with a separation of $\approx0.8\kpc$.
Additionally, AT2022wtn, whose galaxy is absent from the galaxy catalogs, occurred in the smaller galaxy in an ongoing minor merger \citep{Onori_2025}.

Applying the same cross-match to the 21 TDEs in the ASAS-SN catalog \citep{Desai_2026}, we find classifications for 14 galaxies: three are satellites --  AT2019qiz (appearing in \cite{Stein_2026} sample as well), AT2020vwl \citep{Goodwin_2023}, and AT2023clx, whose galaxy is the smaller of two merging galaxies \citep{Hoogendam_2024} -- and one is AT2024tvd. 
In contrast, \cite{Desai_2026} classify only AT2024tvd as an offset event, and consequently estimate a relative off-nuclear TDE rate of $\sim1\%$.

A systematic environmental classification of  TDEs, together with the upcoming increase in TDE detections, will constrain the TDE rate in satellites and their radial distribution, and test whether it is consistent with following the satellite galaxy population as minor mergers predict. 
An enhancement of off-nuclear TDEs at smaller separations from massive galaxies compared with the distribution shown in Fig.~(\ref{fig:2}) would be particularly interesting. 
Such deviations could be due, e.g., to additional off-nuclear TDEs from previously ejected SMBHs.

\subsection{$\Psat$ -- radial distribution}\label{sec:obs_P}
The probability of finding a satellite at separation $R$, per logarithmic radial bin, is proportional to its residence time, $\Psat\approx\tdf\l(R\r)/\tdf\l(0.5\Rvir\r)$.
For a tidally truncated satellite at $R\gg\Rh$, this gives $\Psat\propto R$ (Eq.~\ref{eq:Tdf_2}).
Within the host's sphere of influence, the DF timescale flattens, and the satellite's radial distribution becomes sensitive to whether the SMBHB hardens efficiently or stalls as three-body encounters become the main driver of its orbital evolution (see \S\ref{sec:smbhb}).

This radial scaling is qualitatively consistent with observations showing that the cumulative number of satellites increases roughly linearly with projected separation, with a weak dependence on host mass \citep{xSAGAI_2022}.
This is observed across various surveys: ELVES \citep{Carlsten_2020b}, ELVES-Dwarf \citep{ELVESII_2026}, Merian \citep{Pan_2026,Guerra_2026} and SAGA \citep{SAGAIII_2024} for MW-like and sub-MW hosts, and SDSS \citep{Tollerud_2011,Lares_2011,Tal_2012}, HST \citep{Nierenberg_2011,Nierenberg_2012}, or GAMA \citep{Prescott_2011} for more massive hosts\footnote{Some studies report somewhat flatter distributions \citep{Chen_2008,Lares_2011} or a stronger dependence on host mass \citep{Guo_2012,Wang_2014}. 
A detailed comparison across surveys with different selection criteria is beyond the scope of this paper.}. 

\begin{figure}[h]
    \centering
    \includegraphics[width=8.6cm]{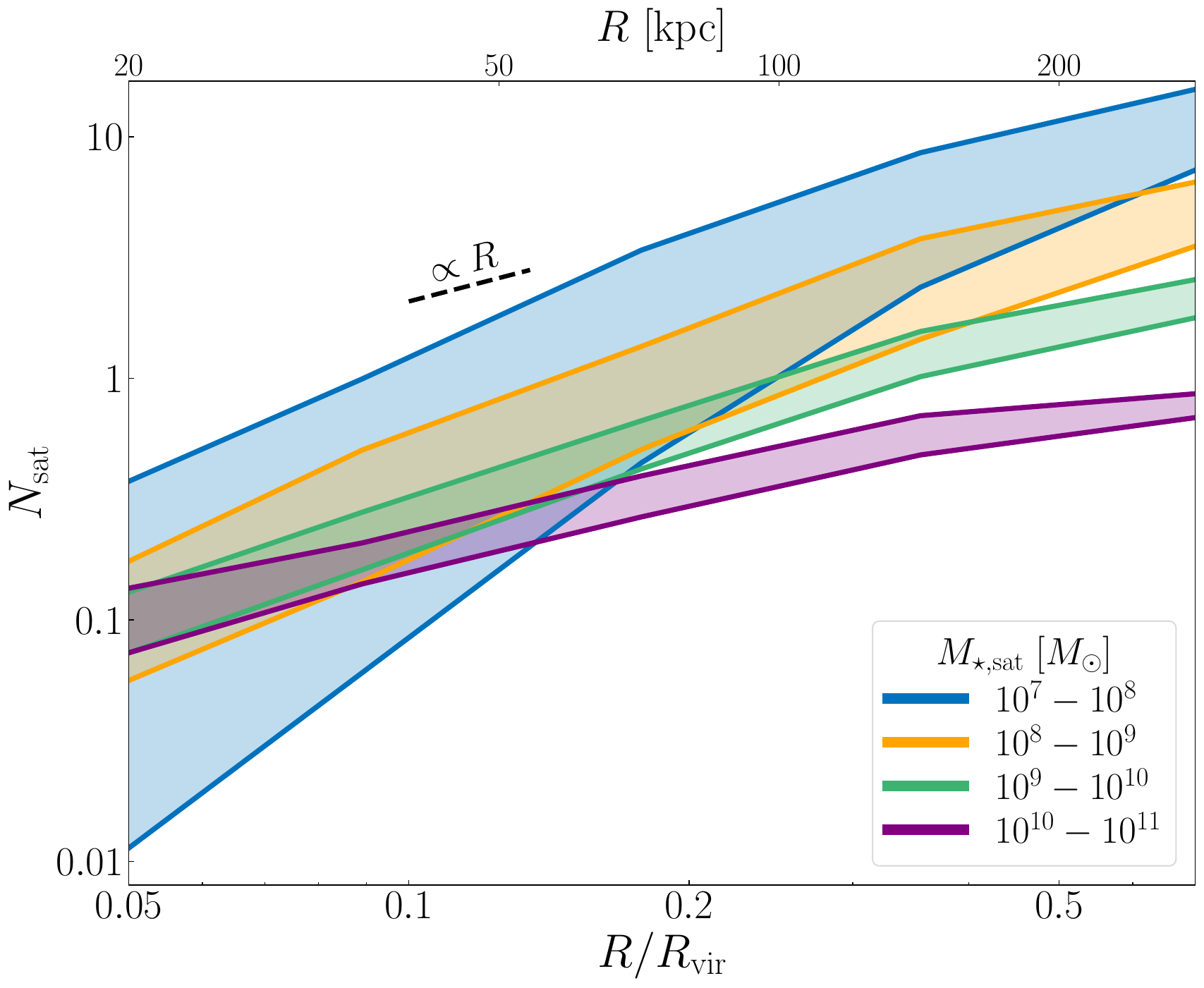}
    \caption{Average number of satellites per logarithmic radial bin from the empirical UniverseMachine (UM) model.
    We bin satellites according to their unstripped stellar mass, shown by different colors. All satellites are around hosts with stellar masses $\log \l(M_{\star,h}/\Msun\r)=10.5-11.5$. 
    The shaded bands span the variation across catalogs UM DR1 \citep{Behroozi_2019}, Uchuu-UM \citep{Aung_2023}, and UM-SAGA \citep{Wang_2024}.
    The dashed black line shows the linear scaling predicted by our model.
    We consider separations $R>0.05\Rvir$, below which satellite counts are more sensitive to simulation resolution and subhalo identification and tracking algorithms.
    The upper x-axis shows approximate distances in kiloparsecs, assuming an average $\Rvir\approx400\kpc$.
    }
    \label{fig:3}
\end{figure}

Figure~\ref{fig:3} presents the average number of satellites per logarithmic radial bin around hosts with stellar masses $\sim10^{11}\Msun$ from UM catalogs based on different cosmological dark matter simulations, UM DR1 \citep{Behroozi_2019} and Uchuu-UM \citep{Aung_2023}, and on a calibration to lower-mass satellites observations, UM-SAGA \citep{Wang_2024}.
The numerical results broadly follow a linear trend at separations of a few tens to a hundred kiloparsecs. At larger separations, $R\gtrsim0.5\Rvir$, deviations from the linear scaling are expected, as the dark matter halo density falls more steeply than in our singular isothermal sphere approximation.
We limit the UM results to $R\gtrsim0.05\Rvir$, as satellite counts at smaller separations are more sensitive to simulation resolution and subhalo identification and tracking algorithms. 

Future observations of the offset TDE population could potentially constrain the satellite distribution at small separations, thus helping connect minor galaxy merger rates to SMBHB coalescence rates.

\subsection{Offset IMBH TDEs} \label{sec:imbh}
Observations of offset TDEs offer a promising avenue for probing the elusive IMBH population \citep{Greene_2020}, constraining their abundance and occupation fraction in satellite galaxies.

The detectable offset IMBH TDE rate is roughly 
\begin{equation}\label{eq:Noff}
\Noff \approx \nsat\Vobs \GamTDE,    
\end{equation}
where $\Vobs$ is the effective volume within which a TDE can be detected, $\nsat=\Phi_{\bullet}\fsat\Psat/\l(1+\fsat\r)$ is the underlying number density of IMBHs, and $\Phi_\bullet$ the SMBH mass function. 
The factor of $\l(1+\fsat\r)$ corresponds to our definition of $\fsat$ as the satellite-to-central fraction (\S\ref{sec:obs_f}).

We focus on large separations ($R\gtrsim1\kpc$), which dominate the satellite TDE population (see Fig.~\ref{fig:2}), particularly for lower-mass satellites whose longer DF timescales may prevent them from reaching smaller separations.
Although uncertain, these longer residence times, together with the trend toward more abundant lower-mass satellites, suggest that IMBHs may be more strongly represented in the offset TDE population than among central TDEs.

Consequently, we approximate the IMBH TDE rate, $\GamTDE$ in Eq.~(\ref{eq:Noff}), by its value for an isolated galaxy, neglecting any tidal enhancements.
However, even in this limit, this rate strongly depends on the formation history and subsequent coevolution of the IMBH and its stellar environment. 
Predictions in the literature span orders of magnitude, from $\sim10^{-4}\pyr$ to $\sim10^{-8}\pyr$ \citep[e.g.,][]{Pestoni_2021,Rizzuto_2023,Tang_2024,Chang_2025,Prieto_2025,Hannah_2025} and can strongly depend on redshift \citep{Fragione_2018b,Williams_2026}.

For SMBHs, the assumption of a relaxed cusp with a stellar mass comparable to that of the SMBH, together with the $\Mb\propto\sigin^4$ relation, allows the TDE rate to be estimated from the SMBH mass alone (Eq.~\ref{eq:rate_tde_iso}).
For IMBHs, on the other hand, the $\Mb-\sigin$ relation is poorly constrained \citep[with theoretical arguments suggesting a different scaling][]{Nitzan_2026}, and their stellar environments can range from globular clusters to dwarf galaxies.
Order-of-magnitude estimates of the IMBH TDE rate as a function of its mass and the surrounding stellar density and velocity dispersion are given in Appendix~\ref{app:imbh}.

We adopt a conservative upper bound for the TDE rate by extrapolating the SMBH's rate (Eq.~\ref{eq:rate_tde_iso}) to the IMBH mass range.
The fraction of IMBHs residing in dense cusps, as implicitly assumed in this extrapolation, versus those in lower-density stellar environments is unknown.

As an illustrative example, an IMBH in Omega Centauri \citep[whose presence remains debated; e.g.,][]{Haberle_2024,Hernandez_2025} would have a TDE rate of $\sim10^{-7}\pyr$, based on Eq.~(\ref{eq:rate_tde_imbh_cusp2}), assuming $\Mb\approx5\times10^4\Msun$, $\rho_c\sim10^{3.5}\Msun\pc^{-3}$, and $\sigin\approx20\kms$ \citep{Baumgardt_2018b,Haberle_2024}. 
This estimate is far below our conservative upper bound, which gives $\sim4\times10^{-5}\pyr$ for the same IMBH mass (Eq.~\ref{eq:rate_tde_iso}).

An additional uncertainty is the luminosity of IMBH TDEs, setting their observable volume in a flux-limited survey, where $\Vobs\propto L^{3/2}$.
Assuming Eddington-limited emission, $L_{\rm Edd}\propto\Mb$, leads to a strong suppression of their detectability, as $\Vobs\propto \Mb^{3/2}$. This cap of the luminosity at about Eddington appears broadly consistent with optically selected TDEs of $\Mb \lesssim 10^6\Msun$ \citep[e.g.,][]{Yao_2023,Mummery_2024}. 
It is also suggested by some theoretical models of IMBH TDEs \citep{Martire_2026}. 

However, IMBH TDEs may reach super-Eddington luminosities if the emission is powered in outflows. 
In that case, $L/L_{\rm Edd}\sim\l(\dot{E}/L_{\rm Edd}\r)^{1/3}$, where $\dot{E}$ is the wind kinetic power which is assumed to follow the peak mass fallback rate, $\dot{E}\propto\Mb^{-1/2}$ \citep{Strubbe_2009,Linial_2024}. 
This emission is likely to be in the optical-UV, not X-rays, because of the larger emitting area of the outflow.
Emission from super-Eddington outflows may result in a weaker mass dependence, $L\propto\Mb^{1/2}$ and $\Vobs\propto\Mb^{3/4}$. 
We stress that these arguments apply to quasi-thermal emission and are not applicable to jet-powered TDEs whose luminosities can exceed Eddington by an even larger factor.

We estimate the potential contribution of IMBHs to the observed offset TDE population, relative to a fiducial $\Mbs=10^6\Msun$ SMBH, as
\begin{equation}\label{eq:Foff_imbh}
\begin{aligned}
    \tFoffobs&\approx\frac{\tNoff\l(\Mb\r)}{\tNoff\l(10^6\Msun\r)},
    \end{aligned}
\end{equation}
where $\tNoff=\Noff/\nsat$ is the detected TDE rate normalized by the IMBH number density. 
This isolates the intrinsic detectability from the highly uncertain population abundance \citep{Zou_2025,Burke_2025}; put differently, we estimate how much more abundant IMBH satellites must be to yield detection rates comparable to those of the fiducial SMBH population.

\begin{figure}[ht!]
    \centering
    \includegraphics[width=8.6cm]{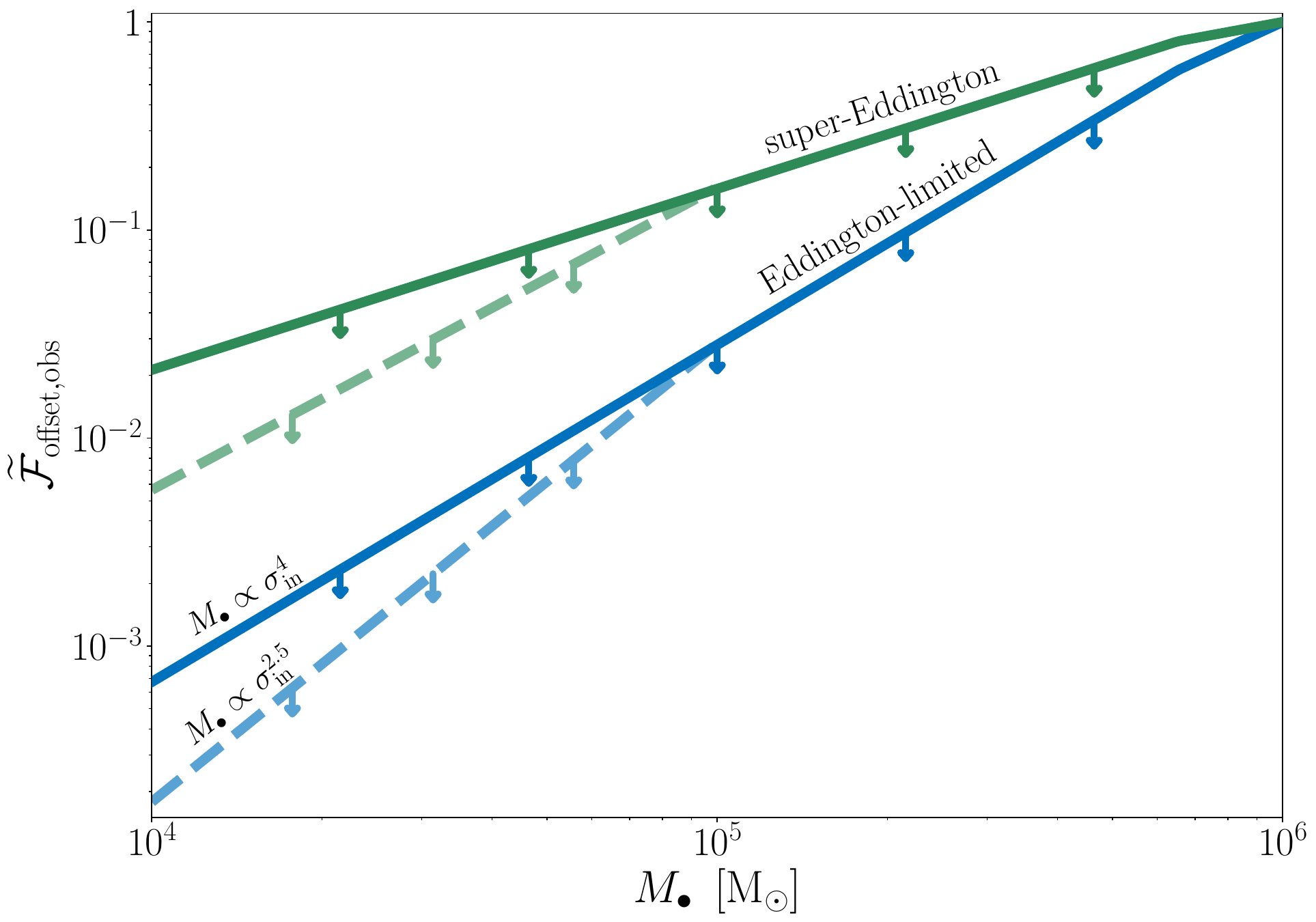}
    \caption{Potential contribution of IMBH TDEs in a flux limited survey relative to those from a $\Mb=10^6\Msun$ SMBH (Eq.~\ref{eq:Foff_imbh}), accounting for their modified disruption rates and luminosities. 
    We normalize by the unknown IMBH number density and satellite fraction to isolate intrinsic detectability; the inverse of the plotted ratio indicates how much more abundant IMBHs must be to yield comparable detection rates to those of $10^6 M_\odot$ BHs.
    Solid curves adopt a conservative upper bound on the TDE rate by extrapolating the SMBH scaling (Eq.~\ref{eq:rate_tde_iso}) to lower masses, i.e., assuming that IMBHs are similarly embedded in dense, relaxed stellar cusps.
    However, IMBH stellar environments are highly uncertain, and TDE rates could be orders of magnitude lower if, for example, they reside in lower-density stellar cores.
    Blue and green curves assume Eddington-limited and super-Eddington emission, respectively, setting the observable volume.
    Dashed lines illustrate the effect of adopting $\Mb\propto\sigin^{2.5}$ for $\Mb\lesssim10^5\Msun$ \citep[as suggested by][]{Nitzan_2026}.
    }
    \label{fig:4}
\end{figure}

Our adopted upper bound, as shown in Fig.~(\ref{fig:4}), scales as $\tFoffobs\propto \Mb^{1.6}$ 
for Eddington-limited emission (solid blue curve), and $\tFoffobs\propto \Mb^{0.9}$ 
for super-Eddington emission (solid green curve).
For $\Mb\lesssim10^5\Msun$, we also show (dashed lines in Fig.~\ref{fig:4}) the resulting rate if adopting $\Mb\propto\sigin^{5/2}$ \citep{Nitzan_2026}, leading to a steeper mass dependence of the TDE rate, $\GamTDE\propto\Mb^{19/27}$.

Figure~\ref{fig:4} shows that  even if a significant fraction of IMBHs have TDE rates near our adopted upper bound, IMBHs must be a few orders of magnitude more abundant than SMBHs to contribute significantly to the observed TDE population in a flux limited survey.   

Nonetheless, off-nuclear TDEs may offer better prospects for isolating the IMBH population than nuclear TDEs because IMBHs may be more strongly represented in satellites than in central galaxies \citep[see Fig.~6 in][]{Greene_2020}.
The lack of lower-luminosity candidate IMBH TDEs in the ZTF survey is consistent with our estimates here of the difficulty detecting IMBH TDEs in flux limited surveys.

Notably, several off-nuclear X-ray transients have been proposed as candidates for TDEs by IMBHs (including HLX-1 and 3XMM-J141711, as mentioned in \S\ref{sec:intro}). 
However, as they were not found in a systematic flux-limited survey, their implications for TDE rates and IMBH abundances are more difficult to assess.

\section{Ejected SMBHs}\label{sec:wand_smbh}
An SMBH (or IMBH) in the outskirts of a massive galaxy may originate from either an infalling satellite, as discussed so far, or an ejection from the galaxy center via post-merger GW recoil \citep{Madau_2004,Komossa_2008,Stone_2012} or a three-body interaction with a pre-existing SMBHB \citep{Volonteri_2005,Hoffman_2007}. 

The GW recoil scenario leaves the host galaxy without a central SMBH. 
This is disfavored for the observed events, given evidence for SMBHs at the hosts' centers and the large discrepancy between the inferred host SMBH masses ($\sim10^8\Msun$) and those of the disrupting SMBHs \citep[$\sim10^6\Msun$; see discussions in][]{Yao_2025_offset,Stein_2026}.

More broadly, significant GW recoil kicks, required for the SMBH to reach $\sim\kpc$ offsets, arise in mergers of comparable-mass, spinning SMBHs \citep{Campanelli_2007,Lousto_2011}. 
Such configurations are likely less common, as they involve a preceding major merger and rapidly spinning SMBHs with favorable spin orientations. 
A three-body interaction with an SMBHB can eject a lower-mass SMBH at high velocities \citep{Yu_2003,Hoffman_2007}, while leaving the more massive binary at the center. 
The frequency of such encounters depends on the minor merger rate and the abundance and lifetimes of SMBHBs.

The ejected SMBH retains only stars within 
\begin{equation}\label{eq:R_bou}
    \Rbou\sim \frac{G\Mbw}{\vrel^2},     
\end{equation}
where $\Mbw$ and $\vrel$ are its mass and relative velocity, respectively.
The resulting TDE rate (Eq.~\ref{eq:empty_lc}) is
\begin{equation}\label{eq:rate_wand_bound}
\begin{aligned}
&\GamWanb\sim \lrp{\Rbou}{\rhw}{9/2-2\gamma}\Gamma_{\rm empty}\l(\rhw\r)\\
&\sim 2\times10^{-7}\pyr\lrp{\Mbw}{10^6\Msun}{1/4}\lrp{\vrel}{10^3\kms}{-2},
\end{aligned}
\end{equation}
where $\rhw$ is the radius of influence that an SMBH of mass $\Mbw$ would have at the center of its own galaxy, and $\gamma$ is the surrounding stellar density slope.
Notably, in such a strongly truncated cusp, where $\Rbou\ll\rhw$, resonant relaxation may enhance this two-body scattering estimate by up to two orders of magnitude \citep{Komossa_2008}, though the rate remains below its isolated value (Eq.~\ref{eq:rate_tde_iso}).

The retained stellar population may be modified by the ejection process. 
The SMBHB evolution preceding GW recoil is expected to flatten the cusp, yielding $\gamma\approx0.5-1$ \citep[e.g.,][]{Milosavljevic_2001,Sesana_2008}. Nonetheless, as a rough estimate, the second line of Eq.~(\ref{eq:rate_wand_bound}) adopts the standard BW cusp slope, $\gamma=7/4$.
In a three-body slingshot, the characteristic separation of the SMBHs is $R\sim G\Mbh/\vrel^2$, and so the stellar cusp that remains bound to the ejected SMBH is truncated at $R^{\l(\rm 3B\r)}_{\rm bound}\sim\Rbou\l(\Mbw/\Mbh\r)^{-2/3}$.

In parallel, a wandering SMBH deflects ambient stars into its loss cone as it moves through the host galaxy. 
An ``$n\Sigma v$'' estimate yields a TDE rate from these stars of
\begin{equation}\label{eq:rate_wand_cap}
    \begin{aligned}
    \GamWanc\approx&8\times10^{-7}\pyr\lrp{R}{\Rh}{-2}\lrp{\Mbw}{10^6\Msun}{4/3}\\
    &\times\lrp{\vrel}{10^3\kms}{-1}\lrp{\Mbh}{10^8\Msun}{-1/2},
    \end{aligned}
\end{equation}
where the encounter cross section is dominated by gravitational focusing, $\Sigma\approx 2\pi G\Mbw\rlc/v_{\rm rel}^2$. 
Both the bound and capture TDE rates for ejected SMBHs (Eqs.~(\ref{eq:rate_wand_bound}) and (\ref{eq:rate_wand_cap}), respectively) are much lower than that of an SMBH of comparable mass sinking with its galaxy during a minor merger (see Fig.~\ref{fig:1}).

Considering high-velocity ejections, the ejected SMBH's residence time is $\sim R/\vrel$.
Thus, the offset TDE distribution from ambient-star captures scales as\footnote{In fact, the stellar density declines more steeply at the outskirts of galaxies than in our simple singular isothermal sphere approximation (see Eq.~\ref{eq:rho} and its following discussion). Therefore, the ambient-star capture rate, and the corresponding radial distribution of offset TDEs, should decline even faster than implied by Eq.~(\ref{eq:rate_wand_cap}).} $\propto 1/R$.
The disruption rate of stars from the retained bound cusp is roughly constant, resulting in an offset TDE distribution rising linearly with $R$, as in the minor merger case, but with lower overall normalization (see Fig.~\ref{fig:2}). 
Furthermore, depletion of the bound stars may suppress this contribution before the SMBH reaches kiloparsec offsets \citep{Komossa_2008}.

For lower-velocity ejections, SMBHs remain bound to their host galaxies. 
Their potentially long residence times can similarly contribute to the production of offset TDEs, mostly by disruptions of bound stars \citep{Stone_2012}, but the resulting radial distribution need not scale linearly with separation.
Such bound wanderers may accumulate and outnumber the more extreme high-velocity ejecta, though their contribution to the observable offset TDEs at large separations depends sensitively on their ejection velocities, post ejection orbital evolution, and the survival of their bound stellar cusps.

We conclude that (a) the TDE rate for an ejected SMBH is lower than for an SMBH in a merging satellite, where it remains at the isolated rate for $R\gtrsim1\kpc$, and (b) while the SMBH ejection rate is poorly constrained, it represents a subset of galaxy merger outcomes and so their overall rate should be a fraction of the galaxy merger rate \citep[as qualitatively shown in different cosmological simulations; e.g.,][]{Izquierdo_2020,Untzaga_2024,Satheesh_2025}.
Both of these points suggest that minor mergers dominate the overall off-nuclear TDE rate.
This expectation can be confirmed through the observed radial distribution: an approximately linear rise with separation would favor the minor merger channel.

\section{Discussion \& Summary} \label{sec:sum}
In this work, we study the origins and observational implications of off-nuclear TDEs,
estimating their rates both during minor galaxy mergers and following SMBH ejection from galactic nuclei, as shown in Fig.~(\ref{fig:1}). 
We argue that putting kpc-scale off-nuclear TDEs in context requires
understanding the broader population of TDEs in satellite galaxies of more massive hosts.

We find that minor mergers likely dominate the off-nuclear TDE population and suggest a corresponding observational signature: at offsets of order of kiloparsecs and larger, the number of TDEs is roughly given by $\approx\fsat\l(R/\Rvir\r)$, scaling linearly with distance from the host. The total TDE rate in satellite galaxies is set by the satellite-to-central ratio, $\fsat$, which is expected to be a few tens of percent (see Fig.~\ref{fig:2} and \S\ref{sec:obs_f}).  Because of tidal stripping, the smaller separation off-nuclear TDEs are likely to have lower mass stellar hosts relative to TDEs in the outskirts of more massive halos.

An additional contribution to the off-nuclear TDE rate can come from SMBHs ejected from the galactic center by GW recoil or three-body interactions. 
The TDE rates for SMBHs ejected at velocities above $\sim1000\kms$, by these processes are much lower than those for merging satellites (Fig.~\ref{fig:1}).   
This is part of the reason why we expect minor mergers (i.e., infalling satellites rather than outgoing SMBHs) to dominate the off-nuclear TDE rate. 
However, if galaxies host a large population of lower-mass SMBHs ejected at lower velocities, they will remain bound to the galaxy. 
Their dynamical friction timescales can easily exceed the Hubble time, allowing them to accumulate over the host galaxy's history.
This would show up observationally as an excess above the off-nuclear TDE rate shown in Fig.~(\ref{fig:2}), primarily in the inner regions of the host galaxy.

Focusing on minor mergers, the off-nuclear TDE rate relative to standard central TDEs depends on the satellite-to-central ratio, the satellite radial probability distribution, and the TDE rate enhancement due to tidal torques during the merger.  
We adopt a simplified approach, using the full loss cone as a benchmark to estimate, at the order-of-magnitude level, the stellar consumption rate induced by tidal torques during the merger, without modeling the complex evolution of individual stellar orbits.
Our rate estimates for both the satellite and the host are broadly consistent with results in the literature across different regimes, including detailed studies of chaotic orbits and secular KL dynamics around hard SMBHBs (see \S\ref{sec:tides}).

The majority of off-nuclear TDEs occur at large separations, $R\gtrsim1\kpc$, where the satellite's TDE rate is essentially unaffected by the host. 
As a result, the off-nuclear TDE radial distribution follows that of the satellites, resulting in the roughly linear scaling mentioned above, and their overall abundance depends on the satellite-to-central ratio (with satellites defined here as residing interior to the virial radius of a more massive halo).
Estimates based on galaxy close-pair observations suggest that it should be at least a few percent, while UniverseMachine models calibrated to the observed galaxy population suggest it can reach $\approx 25-50 \%$ (see \S\ref{sec:obs_f}).

Thus, TDEs in satellites should constitute a significant fraction of the observed TDE population (as is the case for galaxies), with the majority occurring at large separations of order hundreds of kiloparsecs (the virial radius of the host halo). 
The exact radial distribution of the satellite TDE rate may differ modestly from the roughly radial scaling exterior to kpc quoted here; this is particularly true on galactic scales where tidal stripping of the galaxies' stars is important in setting the dynamical friction time of the infalling satellite.  

At smaller SMBH separations, $R\lesssim 100\pc$, tides from the host dominate the satellite's loss-cone refilling, enhancing the TDE rate by orders of magnitude once the SMBHs' separation falls below a few parsecs (Fig.~\ref{fig:1}).
However, this enhancement is balanced by shorter residence times and limited stellar supply, resulting in only $\sim1\%$ of off-nuclear TDEs occurring at such separations (Fig.~\ref{fig:2}).

The small spatial offsets at which the satellite TDE rate is dramatically modified are challenging to directly resolve.  Such sources could potentially be inferred from a mismatch between the estimated SMBH mass from the host galaxy scaling relations, tracing the host SMBH, and that obtained from the TDE light curve, corresponding to the satellite SMBH.    If associated with a sufficiently massive host, these flares would appear to violate the maximum SMBH mass limit for TDEs.  

At the opposite end of the mass range, off-nuclear TDEs can help probe and constrain the abundance of IMBHs and their stellar environments. 
The lower luminosity and possibly lower rates of IMBH TDEs make them intrinsically harder to detect; $10^4\Msun$ IMBHs would need to be at least $\sim2-3$ orders of magnitude more abundant than $10^6\Msun$ SMBHs to yield comparable detection rates in a flux-limited survey (Fig.~\ref{fig:4}). 
Off-nuclear TDEs may nonetheless be more promising than central TDEs for characterizing IMBHs since the latter may be overrepresented in satellites relative to SMBHs.

Our prediction that the fraction of satellite TDEs should be of order tens of percent is based solely on two results:  the satellite fraction for galaxies with stellar masses of $10^9-10^{11} M_\odot$ and the fact that the TDE rate is the same for satellites and centrals when the two are well-separated.   Several previous studies have quoted much lower observed off-nuclear TDE rates \citep{Stein_2026,Desai_2026} but have focused on separations below $\sim10\kpc$ where we indeed find an off-nuclear TDE fraction of $\sim5\%$. 
Our much larger integrated satellite TDE fraction includes satellites out to the virial radius of massive galaxies (which is a useful radial cut in the minor merger context). 
We suggest that observations are likely compatible with this prediction, accounting for the five additional TDEs in satellite galaxies we found by cross-matching galaxy group catalogs with TDE host galaxies (AT2019qiz, AT2020vwl, AT2023clx, AT2025eve, and AT2022wtn; see \S\ref{sec:obs_f}). 

Future observations will definitively quantify the off-nuclear TDE rate on galaxy scales as well as the larger population of TDEs in satellite galaxies. 
A satellite TDE fraction much smaller than predicted here could point to a low occupation fraction for $\sim 10^6 \Msun$ SMBHs in  satellite galaxies.
Alternatively, the fraction could be lower if most TDEs occur in a short lived phase specific to central galaxies, as might be suggested by overrepresentation of post-starburst galaxies in TDE samples \citep{French_2016}.
Finally, an off-nuclear TDE fraction larger than that predicted here would likely require a large population of $\sim 10^6 \Msun$ SMBHs with low associated stellar masses that would have been missed in galaxy surveys.  

We also studied the disruption of stellar binaries as a function of host-satellite separation. The larger binary loss cone allows tidal torques to refill it efficiently at greater SMBH separations than needed to enhance TDEs. 
However, the overall Hills rate is limited by the fraction of binaries surviving evaporation, yielding a roughly constant binary disruption rate as a function of satellite-host separation (Fig. \ref{fig:1}).
These binary disruptions leave captured stars on tightly bound, highly eccentric orbits and eject their companions, potentially as HVSs. 
The captured stars can subsequently produce repeating partial TDEs.

A larger sample of offset TDEs, expected in the coming years from large time-domain surveys such as LSST and Roman, would constrain satellite abundances hosting SMBHs, the time evolution of galaxy minor mergers, and the black hole mass function, particularly in the low-mass SMBH and IMBH regimes.   Moreover, offset TDEs may offer insights into the dynamical evolution of SMBH binaries, from the formation of bound and hard SMBHBs to their eventual coalescence, potentially shedding light on the ``final parsec problem'' and informing predictions for SMBHB merger rates.

\begin{acknowledgments}
The authors thank Scott Tremaine, Suvi Gezari, Yuhan Yao, Ryan Chornock, and Jason Hinkle for valuable comments on the manuscript and Jenny Greene, Muryel Guolo, Andrew Mummery, Mor Rozner, Ryan Chornock, and Chung-Pei Ma for useful discussions. 
BR is supported by the Lyman Spitzer Jr. Fellowship. 
This research benefited from interactions at workshops funded by the Gordon and Betty Moore Foundation through grant GBMF 5076.01.
\end{acknowledgments}

\appendix
\section{TDE rates around IMBHs} \label{app:imbh}
We consider an IMBH, or lower-mass SMBH, embedded in a stellar core with constant density $\rho_c$ and velocity dispersion $\sigma_c$.
The characteristic core radius and enclosed stellar mass are $R_{\rm core}\approx \sigma_c/\l(G\rho_c\r)^{1/2}$ and $M_{\rm core}\sim \sigma_c^3/\l(\rho_c G^{3}\r)^{1/2} $, respectively.
Beyond the core, we approximate the stellar density as a singular isothermal sphere, with $\rho\propto r^{-2}$.

As before, the radius of influence is defined as $\rh=G\Mb/\sigma_c^2$, and within it we assume the stellar density follows a BW cusp. 
However, unlike in our fiducial SMBH model, the cusp normalization is set by the surrounding core density, yielding an enclosed stellar mass $M_{\star}\l(\lesssim\rh\r)\sim M_{\rm core}\l(\rh/R_{\rm core}\r)^3$ that may be much smaller than the IMBH mass.

Generalizing the calculation in \S\ref{sec:tde_intro}, with the velocity dispersion and stellar density at $\rh$ kept explicit, yields
\begin{equation}\label{eq:rate_tde_imbh_cusp1}
    \GamIMBH\approx7\times10^{-8}\pyr\lrp{r_c}{\rh}{}\lrp{\rho_c}{10^4\Msun\pc^{-3}}{2}\lrp{\Mb}{10^5\Msun}{3}\lrp{\sigma_c}{35\kms}{-9},
\end{equation}

where, as discussed above, the rate peaks at $r_c=\min\l\{\rh,\rQ\r\}$, and
\begin{equation}\label{eq:rQ_imbh}
    \frac{\rQ}{\rh}\approx 2.5 \lrp{\rho_c}{10^4\Msun\pc^{-3}}{-4/9}\lrp{\Mb}{10^5\Msun}{-20/27}\lrp{\sigma_c}{35\kms}{32/9}.
\end{equation}
If the loss cone is full at $\rh$, then $r_c=\rQ$ and, substituting Eq.~(\ref{eq:rQ_imbh}) into Eq.~(\ref{eq:rate_tde_imbh_cusp1}), the TDE rate is
\begin{equation}\label{eq:rate_tde_imbh_cusp2}
    \GamIMBH\approx10^{-7}\pyr\lrp{\rho_c}{10^4\Msun\pc^{-3}}{14/9}\lrp{\Mb}{10^5\Msun}{61/27}\lrp{\sigma_c}{35\kms}{-49/9}.
\end{equation}

Stars on wider orbits in the core, beyond the sphere of influence, can pass close enough to the IMBH to be disrupted. Their contribution to the TDE rate can be estimated as
\begin{equation}\label{eq:rate_tde_imbh_core}
    \GamIMBH\approx 8\times10^{-7}\pyr\lrp{\rho_c}{10^4\Msun\pc^{-3}}{}\lrp{\Mb}{10^5\Msun}{4/3}\lrp{\sigma_c}{35\kms}{-1}.
\end{equation}

The cusp and core scalings recover the corresponding limits of \cite{Frank_1976} and the $N$-body results of \cite{Baumgardt_2004a}. 
Recently, \cite{Nitzan_2026} investigated capture-driven growth in a mass-segregated, two-component population.


\bibliography{main}{}
\bibliographystyle{aasjournal}

\end{document}